\documentclass{aa}  

\usepackage{graphicx}
\usepackage{xcolor}
\usepackage{txfonts}
\usepackage{subfigure}
\usepackage{comment}
\usepackage[colorlinks=true,
            linkcolor=blue,
            citecolor=blue,
            urlcolor=blue]{hyperref}
\usepackage{amssymb} 
\usepackage{makecell}
\usepackage{booktabs}
\usepackage{float} 
\usepackage{enumitem}
\usepackage{lineno}
\newcommand\hi{$\textrm{H}\,\scriptstyle\mathrm{I}$} 
\newcommand\HI{$\textbf{H}\,\scriptstyle\mathbf{I}$}
\newcommand\kms{$\rm km\,s^{-1}$}
\newcommand\mJy{$\rm mJy\,beam^{-1}$}

\begin{document}

   \title{The \HI{} mass function and overdensity across the obscured part of the Vela Supercluster}

   \author{S. H. A. Rajohnson
          \inst{1, 2}\fnmsep\thanks{Corresponding author: sambatriniaina.rajohnson@inaf.it},
          R. C. Kraan-Korteweg\inst{2},
          L. Staveley-Smith\inst{3},
          K. Said\inst{4},
          S. Kurapati\inst{5},
          \and
          P. Serra\inst{1}
          }

   \titlerunning{The HI Mass Function and density peaks of the VSCL}
    \authorrunning{S. Rajohnson et al.}

   \institute{INAF - Osservatorio Astronomico di Cagliari, Via della Scienza 5, I-09047 Selargius (CA), Italy
         \and
             Department of Astronomy, University of Cape Town, Private Bag X3, Rondebosch 7701, South Africa
         \and
            International Centre for Radio Astronomy Research (ICRAR), The University of Western Australia, 35 Stirling Highway, Australia
        \and
            School of Mathematics and Physics, University of Queensland, Brisbane, QLD 4072, Australia
        \and
            National Centre for Radio Astrophysics, Tata Institute of Fundamental Research, Pune University Campus, Post Bag 3, Ganeshkhind, Pune, 411007, India\\
             }

   \date{Received September 22, 2026; accepted December 9, 2026}
 
  \abstract 
   {The obscured core of the Vela Supercluster (VSCL), located close to the direction of the Local Group (LG) residual bulk flow, is a likely candidate to contribute to the nearby gravitational field. We use \hi{} detections from two deep blind MeerKAT surveys that together cover the Zone of Avoidance (ZOA) within $|b| \lesssim 6.5^{\circ}$ to derive the first deep interferometric \hi{} mass function (HIMF) and quantify the hidden overdensity associated with the VSCL. The combination of sensitivity and redshift coverage substantially extends previous \hi{} studies of the Galactic Plane and enables the first HIMF robust determination of this region. The derived HIMFs are in good agreement with the Arecibo Legacy Fast ALFA (ALFALFA) HIMF, demonstrating that the MeerKAT observations provide an unbiased census of the gas-rich galaxy population despite the extreme Galactic foreground. Using both \hi{} mass densities and galaxy number densities, we identify a two-core structure emerging at the isodensity contour $1+\delta > 2.5$, three hidden peaks within the two VSCL walls in the inner ZOA, with \hi{} mass overdensities of $1+\delta \approx 2$ and peak galaxy overdensities of $1+\delta \approx 3$. Our observations and analysis provide new insights into the crossing of the VSCL walls across the ZOA, substantiating the reality of their connections with the higher latitude cores identified in the Vela-Banzi reconstruction. The \hi{}-derived mass distribution further provides a direct measurement of a modest lower-limit to the mass enclosed by the structures crossing the ZOA.}


   \maketitle
   \nolinenumbers

\section{Introduction}

Despite decades of extensive observational efforts, the amplitude, direction, and convergence scale of the Universe’s large-scale peculiar velocity field remain uncertain. Some studies conclude that the observed motions are dominated by nearby mass concentrations below $40-70~h^{-1}\,$Mpc \citep[e.g.,][]{LyndenBell1989,Strauss1992,daCosta2000, Erdogdu2006a,Erdogdu2006b}, which is largely consistent with $\Lambda$CDM \citep{Scrimgeour2016,Qin2018}, whereas others find evidence for coherent motion on much larger scales (e.g., \citealt{Hudson1999,Hudson2004,Colin2011,Abate2012}), reaching as far out as the Shapley concentration at 150 $h^{-1}\,$Mpc \citep[e.g.][]{Branchini1996,Proust2006,Kocevski2006,Lavaux2010}. More recent analysis of the CosmicFlows-4 catalogue have reported bulk flow amplitudes of 400 \kms{} on scales of $150-200 ~ h^{-1}\,$Mpc \citep{Watkins2023,Whitford2023}. In addition, residuals of reconstructed density and velocity fields indicate a motion of about $200-300$ \kms{} pointing towards $\ell \sim 300^{\circ}$ close to the Galactic Plane (GP), between Shapley and the Vela Supercluster, that persists even after accounting for the density field within $cz \leq 16000$ \kms{}  \citep{Hudson2004,Springob2016,Said2020, Boruah2020, Boubel2024}. 

The origin of these discrepancies remains unresolved, but a major contributing factor is the scarcity of data over roughly a quarter of the extragalactic sky, caused by obscuration from the Milky Way Plane in the region known as the Zone of Avoidance (ZOA). This uncharted volume is a source of uncertainty in cosmic flow studies and cannot be ignored. The ZOA is known to intersect several dynamically important structures (see review by \citealt{Kraan2005}). These include, but are not limited to, the Great Attractor (\citealt{Dressler1987,Steyn2024}), the Centaurus wall \citep{Fairall1998}, the Local Void \citep{Tully1987,Kurapati2024}, the Ophiuchus Supercluster (\citealt{Wakamatsu1997,Louw2026}), the Perseus-Pisces chain \citep{Ramatsoku2016,Ramatsoku2020}, the Crux region (\citealt{Woudt2001,Kraan2026,Steyn2026}), 
and the Vela Supercluster \citep{Kraan2017,Rajohnson2024,Rajohnson2024b,Rajohnson2026}. Consequently, it is important to determine the mass over- and underdensities of the obscured large-scale structures (LSS) in the ZOA beyond the well-probed volumes ($>40\,h^{-1}\,$Mpc), and to assess their contribution to the observed residual motions generated at large distances.

The Vela Supercluster (VSCL; $\ell = 272.5^{\circ} \pm 20^{\circ},b=0^{\circ} \pm 10,cz \sim 18000$ \kms{}) is of particular interest in this context, as it lies close to the  direction of the residual motion. 
In fact, long-term efforts have been dedicated to mapping the LSS in the inner ZOA \citep{Kraan2005}, particularly towards the VSCL \citep{Kraan2015,Kraan2017}, with the aim of reconciling the observed bulk flow with the underlying mass distribution. Early spectroscopic studies of the VSCL mainly traced the higher-latitude outskirts of the structure, whereas recent deep, systematic interferometric \hi{} surveys have enabled a far more detailed census of the \hi{} distribution in gas-rich galaxies at low Galactic latitudes, covering a substantial fraction of the VSCL hidden by the ZOA \citep{Rajohnson2024,Rajohnson2024b}. 
These \hi{} observations revealed a complex, multi-branching system composed of two walls, likely in the process of merging, spanning the redshift range relevant to the residual bulk flows. A prominent overdensity was identified near $\ell \sim 270^{\circ}-277^{\circ}$ at velocities of $cz \sim 16000 - 23000$ \kms{}, but it remained unclear whether this structure is sufficiently overdense to produce a non-negligible or appreciable fraction of the residual bulk flow. A recent hybrid reconstruction, combining new galaxy redshifts -- including the present \hi{} observations -- with peculiar velocity distances from the CF4++ catalogue \citep{Courtois2025}, highlighted the VSCL as a major mass concentration, the so called `Vela-Banzi', comparable in mass to Shapley \citep{Hollinger2026}. 

Here we focus exclusively on the high-sensitivity MeerKAT \hi{} observations that systematically mapped the inner ZOA to distances beyond the VSCL $(z \leq 0.08;$ \citealt{Rajohnson2024,Rajohnson2024b}). These observations provide unprecedented depth, sensitivity, and resolution compared with earlier single dish surveys, enabling us to derive the first interferometric \hi{}-selected Mass Function (HIMF) in the ZOA from direct detections of gas-rich galaxies. To date, only a limited number of interferometric surveys have lead to HIMF measurements beyond the local Universe $(z > 0.06)$. These include the Blind Ultra-Deep \hi{} Environmental Survey (BUDHIES, \citealt{Gogate2022}), which reached $z \sim 0.2$ with 42 direct \hi{} detections over an area of only 1 deg$^2$; the MeerKAT International GigaHertz Tiered Extragalactic Exploration (MIGHTEE) HIMF measurement by \cite{Ponomareva2023}, which comprised 203 direct \hi{} detections over 4.8 deg$^2$ out to $z \leq 0.084$; and the Looking at the Distant Universe with MeerKAT Array (LADUMA) HIMF measurement by \cite{Kazemi-Moridani2025}, based on 82 sources within a single MeerKAT pointing of ${\sim} 0.8$ deg$^2$ out to $z \leq 0.088$. A major goal of this paper is to measure the HIMF and use the results to independently determine the total \hi{} mass and overdensity of the VSCL at low Galactic latitudes, as well as to identify possible density peaks within the VSCL. 
This paper is organised as follows. Section \ref{sec:data} describes the two blind systematic surveys used in this study. In Section \ref{sec:method}, we outline the construction of a complete galaxy sample using the modified $V/V_{\rm max}$ or Rauzy test. Section \ref{sec:results} presents the resulting HIMFs of galaxies in the wider Vela ZOA region. In Section \ref{sec:overdensity}, we estimate the overdensities of the two large-scale walls using both mass and number densities, compare the overdensity of the VSCL to that of other known superclusters, and describe the associated uncertainties. Our main results and conclusions are summarised in Section \ref{sec:summary}.

Throughout this work, velocities are expressed in the heliocentric optical convention, $V_{\rm hel} = cz$. We adopt a standard $\Lambda$CDM cosmology with H$_0 = 70$ \kms{} Mpc$^{-1}$, $\Omega_{\rm m} = 0.3$, and $\Omega_{\Lambda} = 0.7$ for the HIMF calculations. Distances are expressed in units of $h^{-1}\,$Mpc where $h \equiv H_0/100$, with $h=0.7$ for the adopted cosmology. 

\section{Data}\label{sec:data}

We used two \hi{} surveys that were observed with the MeerKAT 4K L-band correlator, providing 44.3 \kms{} (210 kHz) channels at $z=0$. Although the correlator's frequency coverage extends to higher velocities, the survey data used in this work were restricted to $cz < 25000$ \kms{}. These surveys systematically probe the most obscured parts of the VSCL, where data coverage is practically non-existent at lowest latitudes and quite patchy between $5^{\circ} < |b| < 10^{\circ}$. Only \hi{} allows `systematic' probing of LSS. Our analysis therefore relies exclusively on \hi{} measurements.

\begin{figure*}
\centering
    \includegraphics[width=1.\textwidth]{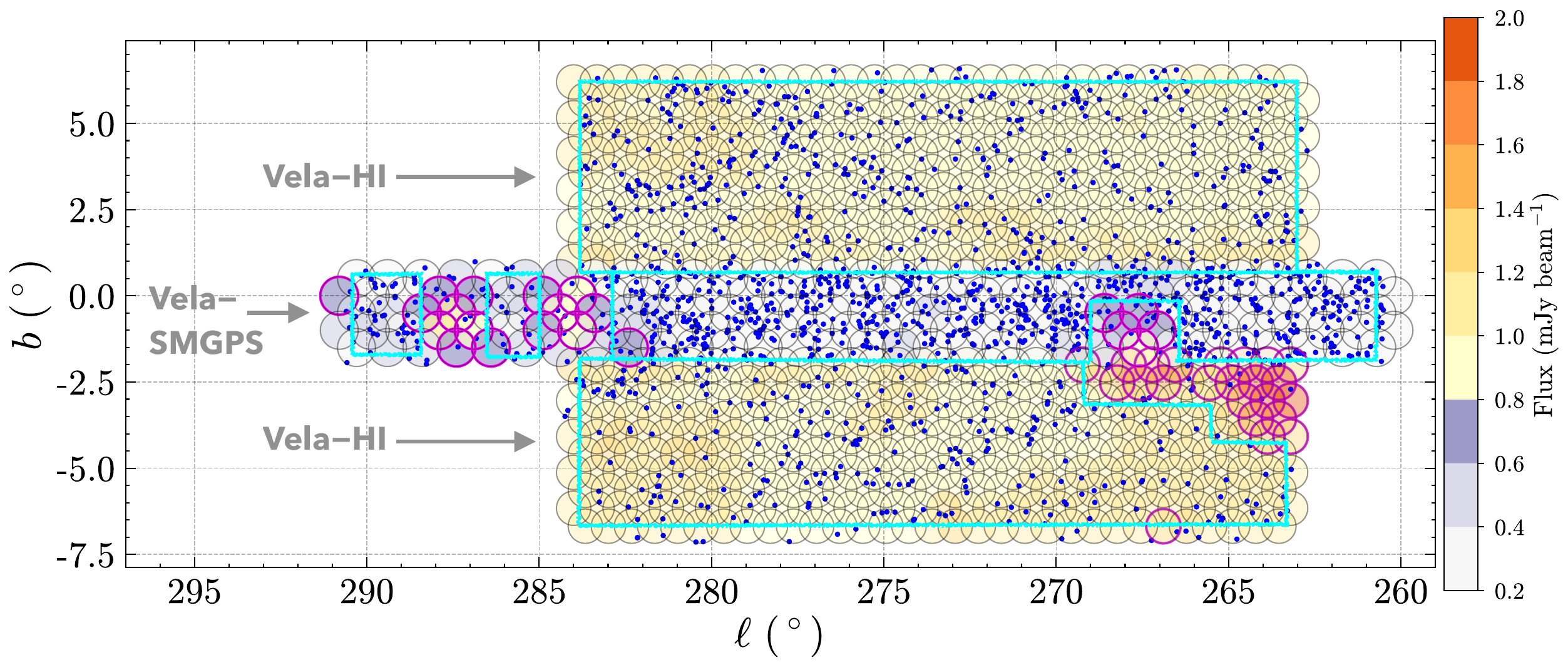}
    \caption{Distribution of \hi{} detections (blue dots) in the Vela$-$SMGPS (central $3^{\circ}$ band) and Vela$-$\hi{} (above and below the GP) surveys. The individual survey pointings are shown as partially overlapping grey circles, with purple and orange shading indicating the RMS noise in each field. Magenta circles mark areas where the local RMS exceeds twice the minimum RMS measured across the corresponding mosaicked survey cubes (RMS $>0.6$ \mJy{} for Vela$-$SMGPS and $>1.35$ \mJy{} for Vela$-$\hi{}). The presence of the Vela Supernova Remnant \citep{Rishbeth1958} particularly prominent at $\ell{\sim}264^{\circ}$. Cyan lines denote the boundaries used to select regions that have been used for the analysis.}
	\label{fig:sky_positions}
\end{figure*}

The first \hi{}-galaxy dataset, the so-called Vela$-$SMGPS
\citep{Rajohnson2024}, was extracted from the SARAO MeerKAT Galactic Plane Survey (SMGPS, \citealt{Goedhart2024}). For a $30^{\circ} \times 3^{\circ}$ strip along the innermost ZOA ($260^{\circ} \leq \ell \leq 290^{\circ}$, $-2^{\circ} \leq b \leq 1^{\circ}$); it encompasses 157 pointings with one-hour integrations (i.e. the circles in Fig. \ref{fig:sky_positions}). These pointings were combined into 10 mosaics, which significantly improved the sensitivity and reduced the local RMS range to $0.29-0.56$ \mJy{}, reaching a mean RMS of 0.39 \mJy{} per 44.3 \kms{} channel at $z=0$ (compared to $0.3-1.1$ \mJy{} in the individual fields). 
Out to $cz < 25515$ \kms{}, $843$ \hi{}-detections were identified.

The second dataset is the MeerKAT Vela Supercluster survey (Vela-\hi{}, \citealt{Rajohnson2024b}). It extends from Vela$-$SMGPS up to higher latitudes $1^{\circ} \leq b \leq 6.2^{\circ}$ and $-6.7^{\circ} \leq b \leq -2^{\circ}$ for the latitude range $263^{\circ} \leq \ell \leq 284^{\circ}$. The survey area of 242 deg$^2$ consists of 667 Nyquist-sampled, 5-minute pointings grouped into 32 mosaics (67h total). The final mosaics span an RMS range of $0.68-1.24$ \mJy{} and achieve a mean RMS of 0.74 \mJy{} per 44.3 \kms{} channel at $z=0$ (compared to $0.8$ to $2.6$ \mJy{} in the individual fields), resulting in $719$ detections out to $cz < 24000$ \kms{}. This leaves 703 unique detections after removing sources duplicated in the narrow overlap regions between Vela$-$\hi{} and Vela$-$SMGPS, located around $b \sim 1^{\circ} \pm 0.25^{\circ}$ and $b \sim -2^{\circ} \pm 0.25^{\circ}$. The key parameters comparing both surveys are summarised in Table 2 of \cite{Rajohnson2024b}.

The two surveys combined cover ${\sim}332$ deg$^2$, in which 1546 \hi{} sources were detected. Of these, 279 galaxy candidates fall within the VSCL velocity range ($cz \sim 19500 \pm 3500$ \kms{}). At these distances, assuming a source line width of 150 \kms{} for the covered RMS range of the two surveys, the surveys reach a $3\sigma~M_{\rm HI}$ mass limit of $\log(M_{\rm HI}/\rm M_{\odot}) = 8.9-10.2$. The lower end of this range reaches approximately one order of magnitude below the characteristic \hi{} mass $M_*$.  

\section{Methods}\label{sec:method}
The construction of the HIMF and the localisation of density peaks within the VSCL require a carefully defined sample with well-characterised sensitivity limits. This completeness can be affected by spatial and spectral noise variations, Radio Frequency Interference (RFI), and residual continuum emission. In this section, we first identify regions with sufficiently uniform noise properties to allow a reliable and homogeneous selection of galaxies. We then use the Rauzy completeness test to determine the survey completeness limits and select galaxies above these limits for the subsequent analysis. 

\subsection{Sample selection and completeness}\label{sec:sample}
The detectability of \hi{} emission of a galaxy depends on both the integrated flux and velocity linewidth, as well as the angular extent of the source. For unresolved sources, galaxies with higher integrated fluxes and narrower linewidths are easier to detect, while lower integrated fluxes spread over broader linewidths are harder to identify from the RMS noise. For resolved sources, the detectability also decreases with increasing angular size, as larger objects produce a lower integrated signal-to-noise ratio at a fixed integrated \hi{} flux. In addition, local noise variations across the survey introduce spatially dependent detection limits. To minimise these effects, we restrict our analysis to regions with relatively uniform sensitivity. We therefore exclude areas with high-RMS noise, particularly those strongly contaminated by (Galactic) continuum sources, e.g. the Vela Supernova Remnant \citep{Rishbeth1958}, as well as the outermost edges of the survey, where sensitivity is non-uniform. To define the excluded regions, we adopt a relative sensitivity threshold corresponding to twice the minimum local RMS measured across the final mosaicked cubes of each survey. This gives RMS thresholds of 0.6 \mJy{} in Vela$-$SMGPS and 1.35 \mJy{} in Vela$-$\hi{}. Figure \ref{fig:sky_positions} shows the contiguous survey pointings covered by both surveys, with regions exceeding these RMS thresholds represented by magenta circles. While these areas are suitable for LSS studies \citep{Rajohnson2024,Rajohnson2024b}, they are excluded for HIMF estimation. The final analysis region, indicated by cyan boundaries, contains 703 detections over 58.2 deg$^2$ in Vela$-$SMGPS and 641 detections over 207.3 deg$^2$ in Vela$-$\hi{}. 

\subsection[Modified $V/V_{\rm max}$ test]{Modified $V/V_{\rm max}$ test}\label{subsec:rauzy_completeness}
As a first step in determining the HIMF, we assess completeness using the Test for Completeness ($T_c$; \citealt{Rauzy2001}), originally developed for magnitude-limited optical surveys and related to the $V/V_{\rm max}$ test \citep{Schmidt1968}. Unlike $V/V_{\rm max}$, the Rauzy test assumes a spatially invariant HIMF shape, making it less sensitive to LSS. 
The test has been widely applied in flux-limited \hi{} surveys \citep[e.g.][]{Zwaan2004, Toribio2011, Staveley2016, Xi2021,Kleiner2025}, often in a modified form that accommodate spatially varying flux sensitivities and differences in velocity linewidths. Throughout this work, we adopt the measured linewidths without correcting for instrumental broadening to maintain consistency with the observed flux measurements.

\begin{figure}
	\centering
	\includegraphics[width=\linewidth]{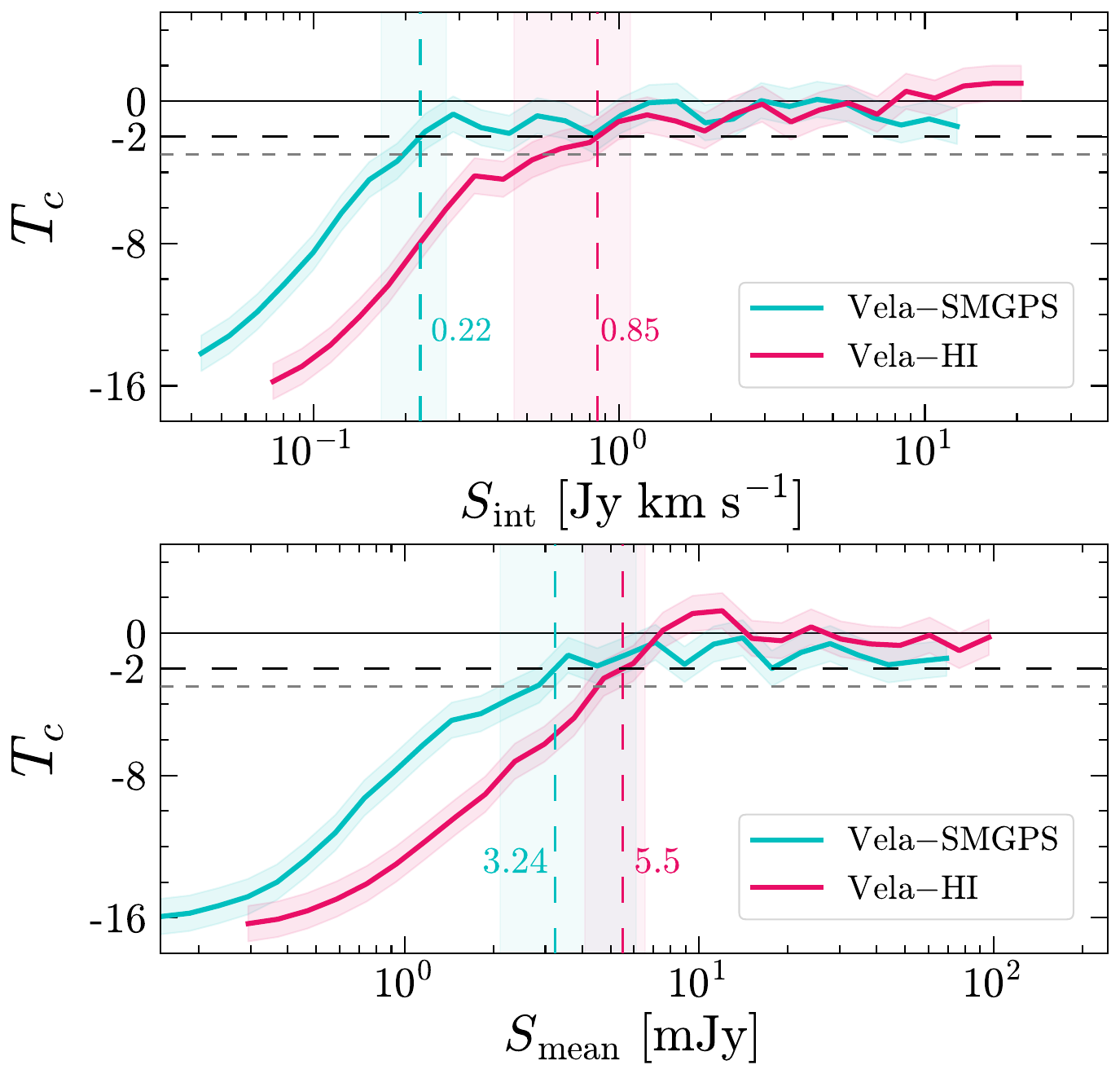}
	\caption{Variation of the Rauzy completeness statistic $(T_c)$ for the integrated flux (top) and mean flux density (bottom) in the Vela$-$SMGPS (cyan) and Vela$-$\hi{} (magenta) samples. Horizontal lines indicate the completeness limits at 97.7\% ($T_c = -2$, black long dashed line) and 99.4\% ($T_c = -3$, grey short dashed line). Vertical lines mark the adopted completeness threshold $(T_c = -2)$ for each sample, and shaded regions represent uncertainties from counting statistics.}
	\label{fig:Rauzy_completeness}
\end{figure}

The completeness limit is identified where $T_c$ steeply declines to negative values, typically at $T_c = -2$ and $T_c = -3$, corresponding to 97.7\%  and 99.4\% confidence levels, respectively (illustrated by closely grey and black dashed lines in Fig. \ref{fig:Rauzy_completeness}). The top panel of Fig. \ref{fig:Rauzy_completeness} shows $T_c$ as a function of integrated flux, while the bottom panel shows the dependence on mean flux density. Shaded regions in Fig. \ref{fig:Rauzy_completeness} indicate uncertainties associated with the counting statistics, $T_c$, and the flux over which the sample could plausibly reach completeness ($T_c = -3$ to $T_c = -2$). We adopt the $T_c = -2$ threshold, selecting the flux measure that shows a clear and steep decline, while maximising the sample size. Details of the Rauzy test are provided in Appendix \ref{sec:Rauzy_appendix}.

\begin{table*}
\small
  \centering
  \caption{Rauzy completeness limits for Vela$-$SMGPS and Vela$-$\hi{} samples.}
  \label{tab:rauzy_completeness}
  \begin{tabular}{l|cccc|cccc}
    \hline
    \hline
    Dataset &
    \multicolumn{4}{c|}{$T_c = -2$} &
    \multicolumn{4}{c}{$T_c = -3$} \\
    \cline{2-9}
    & {$S_{int,\rm lim}$ [Jy \kms{}]} & $f$ & {$S_{\rm lim}$ [mJy]} & $f$ & {$S_{int,\rm lim}$ [Jy \kms{}]} & $f$ & {$S_{\rm lim}$ [mJy]} & $f$ \\
    \cline{2-9}
    & \multicolumn{8}{c}{$cz \leq 24000$ \kms{}} \\
    \hline
    Vela$-$SMGPS (703) & 0.22 & 0.77 & 3.24	& 0.39 & 0.20 & 0.81 & 2.79 & 0.51\\
    Vela$-$\hi{} (641) & 0.85 &	0.47 & 5.50	& 0.57 & 0.58 & 0.62 & 4.52 & 0.61\\
    \hline
    & \multicolumn{8}{c}{$16000 \leq cz \leq 23000$ \kms{}} \\
    \hline
    Vela$-$SMGPS (170) & 0.14 & 0.89 & 0.15	& 1.00 & 0.04 & 1.00 & 0.15 & 1.00\\
    Vela$-$\hi{} (85) & 0.15 &	1.00 & 0.29	& 1.00 & 0.15 & 1.00 & 0.29 & 1.00\\
    \hline
    \end{tabular}
    \begin{minipage}{\textwidth}
    \vspace{0.5em}
    \footnotesize
    \textbf{Notes.} Measured Rauzy completeness limits for integrated flux and mean flux density in the Vela$-$SMGPS and Vela$-$\hi{} samples over the full velocity range ($cz \leq 24000$ \kms{}) and within the VSCL velocity range ($16000 \leq cz \leq 23000$ \kms{}). Values are given at the 97.7\% ($T_c = -2$) and 99.4\% ($T_c = -3$) confidence levels, with $f$ representing the fraction of galaxies above each limit.
    \end{minipage}
\end{table*}

The Rauzy test yields an integrated flux limit of $S_{int,\rm lim} = 0.22$ Jy \kms and a mean flux density limit of $S_{\rm lim} = 3.24$ mJy for Vela$-$SMGPS (cyan solid line); and $S_{int,\rm lim} = 0.85$ Jy \kms, $S_{\rm lim} = 5.5$ mJy for Vela$-$\hi{} (magenta line). As the basis for HIMF construction, we select the integrated flux limit for Vela$-$SMGPS and the mean flux density limit for Vela$-$\hi{}. We chose these specific limits because they yield the largest sample fraction for each survey, encompassing 77\% and 57\% of the respective \hi{} detections, which reduces the final datasets to 540 and 333 galaxies out to their common velocity limit $cz \leq 24000 $ \kms{}. This gives a total of 873 galaxies above completeness $T_c = -2$ across the two individually selected survey samples, corresponding to ${\sim}65$\% of the initial 1344 galaxies.

The same analysis, illustrated in Appendix Fig. \ref{fig:Rauzy_completeness_vscl}, was applied to re-evaluate the survey completeness within the VSCL velocity range, $16000 \leq cz \leq 23000$ \kms{}. Although we preferred limits that maximise the sample fraction, the derived mean flux density limit yielded full completeness ($f=1$) for both surveys. To maintain a defined selection boundary, we instead adopted the derived integrated flux limits, $S_{int,\rm lim}=0.14$ and 0.15 Jy \kms{} for Vela$-$SMGPS and Vela$-$\hi{}, respectively. These values will be used for the analysis in Section \ref{sec:overdensity} in order to estimate the density peaks within the supercluster.  The completeness limits and the fraction of galaxies satisfying their respective limits are provided in Table \ref{tab:rauzy_completeness}.

\section{The \HI{} mass functions of galaxies in the ZoA}\label{sec:results}

We derived the HIMFs for the entire velocity range ($cz \leq 24000$ \kms{}) of the Vela$-$SMGPS, the Vela$-$\hi{}, and the combined samples using the two-dimensional stepwise maximum likelihood (2DSWML) estimator, a density-independent method that minimises the influence of LSS (see Appendix \ref{sec:himf_calc} for details). 
The individual HIMF analyses use the 540 and 333 galaxies that lie above the survey completeness limits derived across this same full velocity range, as defined in Section \ref{subsec:rauzy_completeness}. For the combined HIMF, we instead adopt a common mean flux density limit of $S_{\rm lim} = 5.5$ mJy, corresponding to the more conservative of the two individual limits. Applying this common limit to the 873 individually selected galaxies reduces the sample to 521 galaxies (${\sim}60\%$), which constitute the final combined sample. We adopted mass and velocity-width bins of 0.3 dex and 0.2 dex, respectively. 

\begin{figure*}
\centering
    \subfigure{\includegraphics[width=0.5\textwidth]{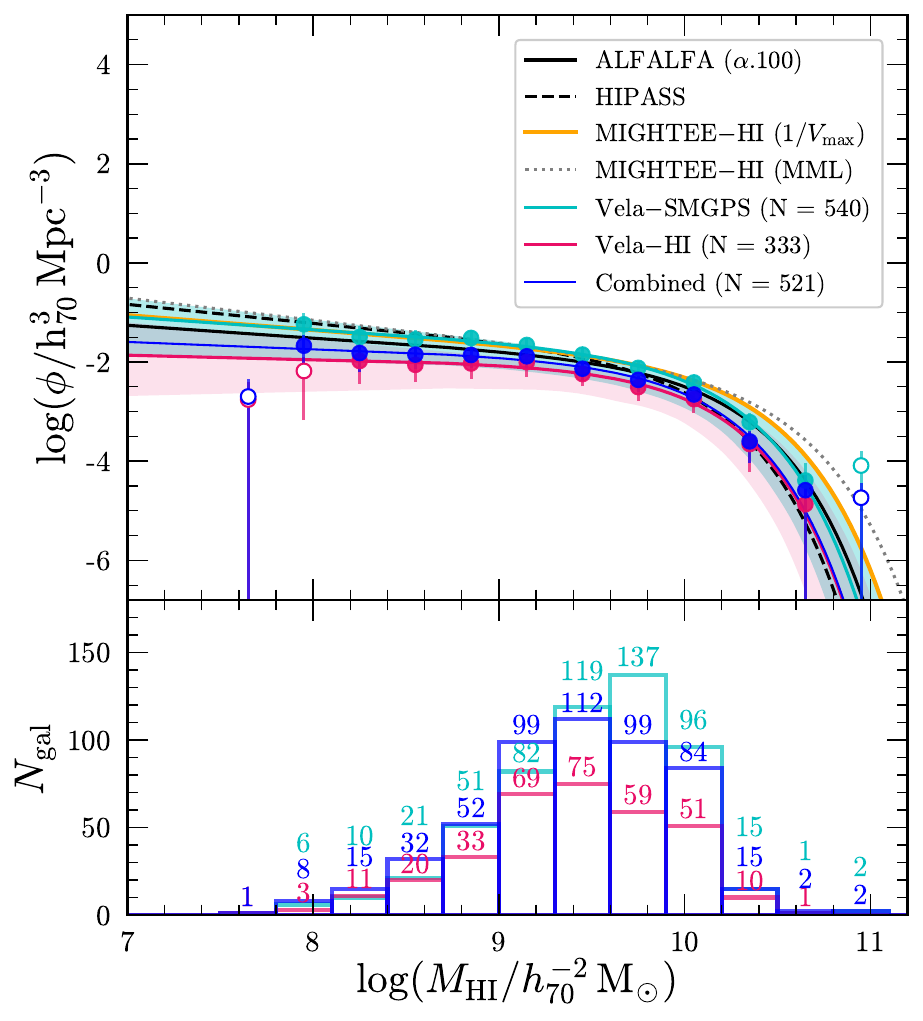}}\hfill
    \subfigure{\raisebox{10mm}{\includegraphics[width=0.48\textwidth]{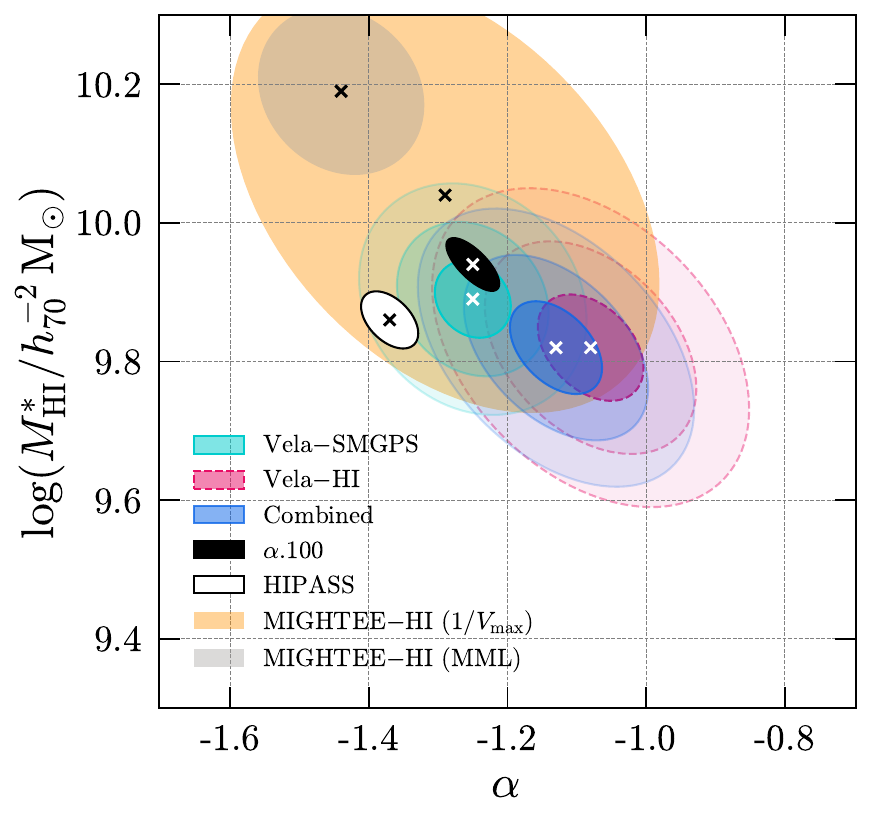}}}
    \caption{Left panel: \hi{} mass functions for the Vela$-$SMGPS (cyan dots), Vela$-$\hi{} (magenta dots), and combined samples (blue dots), each with their best-fitting Schechter functions. Open circles were excluded from the fits. Shaded regions represent the $3\sigma$ uncertainty bands derived from Monte Carlo sampling of the Schechter parameters. The lower sub-panel illustrates galaxy number counts in logarithmic \hi{} mass bins for both samples. For comparison, the HIMF from ALFALFA 100 \citep{Jones2018} is shown as a solid black line, while that from HIPASS \citep{Zwaan2005} as a black dashed line. The MIGHTEE-\hi{} HIMFs derived using the $1/V_{\rm max}$ and MML methods are represented by the solid orange and grey dotted lines, respectively. Right panel: The $\alpha - \log M^*_{\rm HI}$ parameter space showing the Schechter fits for each sample: Vela$-$SMGPS (cyan ellipses), Vela$-$\hi{} (magenta dashed ellipses), combined samples (blue ellipses), ALFALFA 100 (black ellipse), HIPASS (white ellipse), and MIGHTEE-\hi{} (orange ellipse for the $1/V_{\rm max}$ method and grey ellipse for MML method). Each ellipse represents the uncertainties in $\alpha$ and $\log M^*_{\rm HI}$, with cyan and magenta ellipses shaded from dark to light to indicate the $1\sigma$, $2\sigma$, and $3\sigma$ confidence levels.} 
	\label{fig:himf_and_ellipse_plane}
\end{figure*}

The left panel of Fig. \ref{fig:himf_and_ellipse_plane} presents the resulting HIMFs. Cyan, magenta, and blue symbols show the intrinsic number densities per logarithmic \hi{} mass bin, while the solid curves indicate the best-fitting Schechter functions\footnote{Best-fitting Schechter parameters are determined via non-linear least squares minimisation using the \texttt{scipy.optimize.curve\_fit} routine.} (described by Eq. \ref{eq:schechter}). The shaded regions mark the $3\sigma$ confidence intervals obtained from Monte Carlo sampling of the Schechter parameters using 5000 realisations. The histogram below the HIMFs displays the number of \hi{} detections per mass bin. For comparison, we include HIMFs from previous single dish surveys with large galaxy samples such as the Arecibo Legacy Fast ALFA survey (ALFALFA 100; \citealt{Jones2018}, $>23000$ galaxies) and the \hi{} Parkes All Sky Survey (HIPASS; \citealt{Zwaan2005}, ${\sim}4000$ galaxies),\footnote{The HIPASS HIMF has been rescaled from $h_{75}$ to $h_{70}$ for consistency.} shown as solid and dashed black curves, respectively. We also include the first MeerKAT HIMF measurement from \cite{Ponomareva2023}, which probes a similar velocity range but is deeper and unaffected by foreground continuum. Their HIMF estimates based on 203 galaxies, derived using the $1/V_{\rm max}$ and modified maximum likelihood (MML) methods, are shown as solid orange and grey dotted curves, respectively. The lowest- and highest-mass bins (below $10^{7.8}$ and above $10^{10.8} h_{70}^{-2}\, \rm M_{\odot}$) suffer from large statistical uncertainties due to small number counts; our comparison therefore focuses on the well-sampled intermediate mass range.

In the right panel of Fig. \ref{fig:himf_and_ellipse_plane}, the Schechter parameters are projected onto the $\alpha - \log M^*_{\rm HI}$ plane, with the confidence ellipses constructed from the covariance matrix between the correlated parameters $\alpha, \log M^*_{\rm HI}, \sigma_{\alpha}$, and $\sigma_{\log M^*_{\rm HI}}$, defined as:
\begin{equation}
    \tan(2\theta) = 2 \frac{\mathrm{Cov}(\alpha,\log M^*_{\rm HI})}{\sigma_{\alpha}^2 - \sigma_{\log M^*_{\rm HI}}^2},
\end{equation}
where $\theta$ denotes the orientation angle between the slope $\alpha$ and the major axis of the ellipse (see also \citealt{Said2019}). All samples exhibit an orientation of approximately 42$^{\circ}-45^{\circ}$, indicating a strong correlation between the low-mass slope and the knee mass. The $1\sigma$ confidence regions are shown as dark filled ellipses, while progressively lighter shading corresponds to the $2\sigma$ and $3\sigma$ confidence levels. The corresponding survey parameters ($z$, sample sizes, and sky areas), along with the best-fitting Schechter parameters and their Poisson uncertainties, are listed in Table \ref{tab:HIMF_results}. \\

\begin{table*}
\small
  \renewcommand{\arraystretch}{1.2}
  \centering
  \caption{Best-fitting Schechter parameters for the Vela$-$SMGPS, Vela$-$\hi{}, and combined samples analysed in this work, together with results from previous \hi{} surveys for comparison.} 
  \label{tab:HIMF_results}
  \begin{tabular}{lcrccrr}
    \hline
    \hline
    \addlinespace
    Survey &
    $z$ &
    Sample size &
    Sky area (deg$^2$) &
    $\alpha$ & $\log_{10} (M^*_{\rm HI}/{h^{-2}_{70} \rm M_\odot})$ &
    $\Phi_* (10^{-3} ~ h^{3}_{70}$ Mpc$^{-3}$ dex$^{-1}$) \\
    \hline
    Vela$-$SMGPS & $0 < z \leq 0.08$ & 540 & 58.2 & -1.25 $\pm$ 0.06 & 9.89 $\pm$ 0.05 & 6.8 $\pm$ 1.1 \\
    Vela$-$\hi{} & $0 < z \leq 0.08$ & 330 & 207.3 & -1.08 $\pm$ 0.09 & 9.82 $\pm$ 0.06 & 3.6 $\pm$ 0.7 \\
    Combined & $0 < z \leq 0.08$ & 521 & 265.5 & -1.14 $\pm$ 0.07 & 9.82 $\pm$ 0.05 & 4.7 $\pm$ 0.7 \\
    \hline
    MIGHTEE (1/Vmax) & $0 < z \leq 0.084$ & 203 & 4.8 & -1.29$^{+0.37}_{-0.26}$ & 10.04 $\pm~0.24$ & 5.12$^{+0.36}_{-0.40}$ \\
    MIGHTEE (MML) & $0 < z \leq 0.084$ & 203 & 4.8 & -1.44$^{+0.13}_{-0.10}$ & 10.19$^{+0.10}_{-0.13}$ & 3.38$^{+0.21}_{-0.16}$ \\
    ALFALFA 100 & $0 < z < 0.05$ & 23621 & 6501 & -1.25$^{+0.02}_{-0.1}$ & 9.94$^{+0.01}_{-0.05}$ & 4.5$^{+0.2}_{-0.8}$ \\
    HIPASS & $0 < z < 0.042$ & 4010 & 21341 & -1.37$^{+0.03}_{-0.05}$ & 9.86 $\pm$ 0.03 & 4.88$^{+0.65}_{-0.5}$ \\
    \hline
    \end{tabular}
    \begin{minipage}{\textwidth}
    \vspace{0.5em}
    \footnotesize
    \textbf{Notes.} The table includes the redshift ranges, sample sizes, and sky areas used for each HIMF derivation, together with the resulting HIMF parameters. The second part of the table presents HIMF parameters from previous single-dish surveys, the first interferometric HIMF from MeerKAT, based on the MIGHTEE survey \citep{Ponomareva2023}, ALFALFA 100 \citep{Jones2018}, and HIPASS \citep{Zwaan2005}. The HIPASS and MIGHTEE values have both been scaled to $H_0 = 70$ \kms{}\,Mpc$^{-1}$ to allow a direct comparison.
    \end{minipage}
\end{table*} 

\noindent

We begin by examining the HIMF of Vela$-$SMGPS. The cyan points in Fig. \ref{fig:himf_and_ellipse_plane} show the number density values derived using the 2DSWML estimator for the complete sample of 540 galaxies. The best-fitting Schechter parameters are $\alpha = -1.25 \pm 0.06, \log (M^*_{\rm HI}/h^{-2}_{70}\rm M_{\odot}) = 9.89 \pm 0.05$, and $\Phi_* = 6.8 \pm 1.1 \times 10^{-3} ~ h_{70}^3$ Mpc$^{-3}$. The Vela$-$SMGPS HIMF closely follows the low-mass slope of the ALFALFA 100 reference function and the MIGHTEE $1/V_{\rm max}$ estimate, while exhibiting a slightly lower knee mass. However, these differences in $\alpha$ and $\log (M^*_{\rm HI})$, remain consistent within $<1\sigma$. In contrast, our normalisation factor $\Phi_*$ is systematically higher than those reported by ALFALFA 100, HIPASS, MIGHTEE $1/V_{\rm max}$, and MIGHTEE MML ($4.5, 4.88, 5.12,$ and $3.38 \times 10^{-3}~ h_{70}^3$ Mpc$^{-3}$, respectively), corresponding to an excess normalisation ranging from $1.4\sigma$ to ${\sim}3\sigma$.

\begin{figure*}
\centering
    \includegraphics[width=0.9\linewidth]{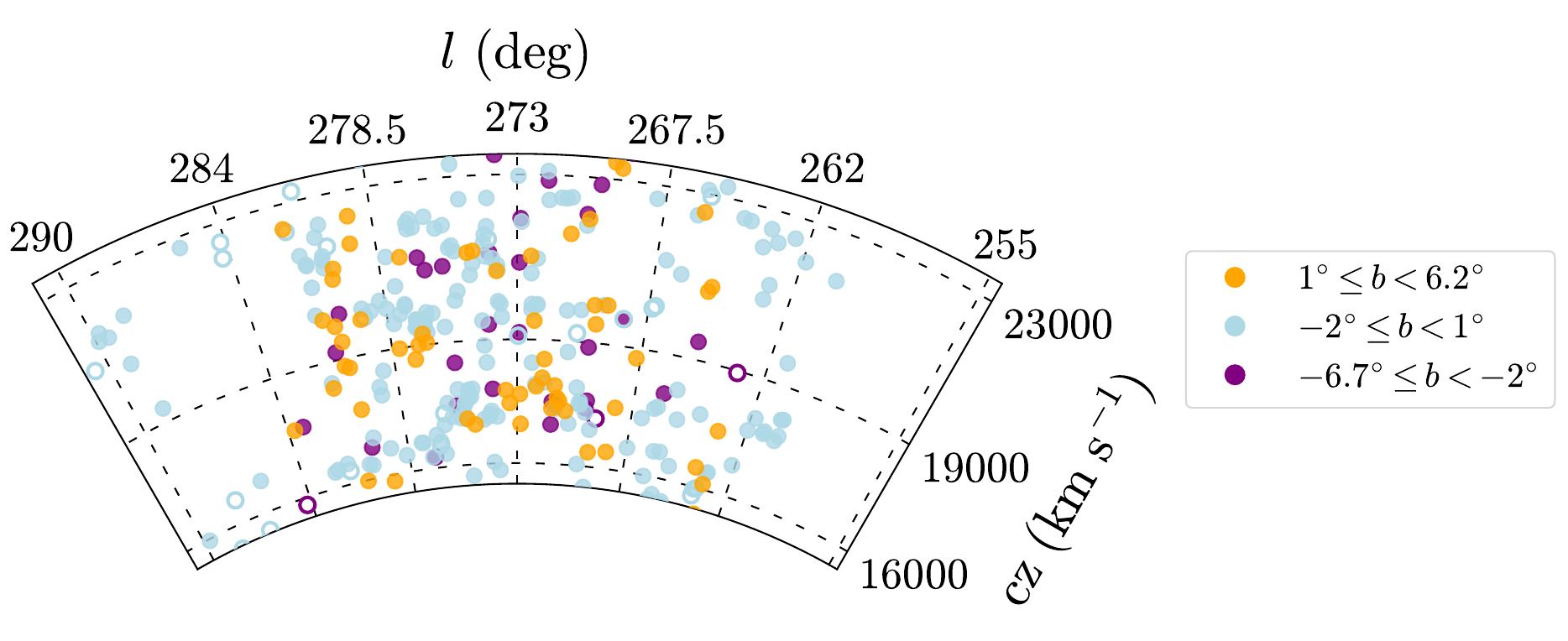}
    \caption{Redshift wedge of \hi{}-detected galaxies across the obscured Vela Supercluster region ($|b| \lesssim 7^{\circ}$) within the velocity range $16000-23000$ \kms{}. Galaxies located within non-uniform noise regions are also shown (open circles). Colours correspond to the following latitude ranges and survey origins: orange ($1^{\circ} \leq b < 6.2^{\circ}$; Vela$-$\hi{}), light blue ($-2^{\circ} \leq b < 1^{\circ}$; Vela$-$SMGPS), and purple dots ($-6.7^{\circ} \leq b < -2^{\circ}$; Vela$-$\hi{}).}
	\label{fig:wedge}
\end{figure*}

On the other hand, the HIMF derived for Vela$-$\hi{} yields best-fitting parameters of $\alpha = -1.08 \pm 0.09,  \log (M^*_{\rm HI}/h_{70}^{-2}$ $\rm M_{\odot}) = 9.82 \pm 0.06$, $\Phi_* = 3.6 \pm 0.7 \times 10^{-3} ~ h_{70}^3$ Mpc$^{-3}$. 
Due to a pronounced suppression at the low-mass end, mass bins below $10^{8.1} h_{70}^{-2}\, \rm M_{\odot}$ were excluded from the Schechter fit. This yields a flatter faint-end slope ($\alpha=-1.08$), which is ${\sim}1.3\sigma$ flatter than the slope of ALFALFA 100. While its knee mass is also $1.5\sigma$ lower than ALFALFA 100, it agrees with HIPASS and MIGHTEE within $1\sigma$. The Vela$-$\hi{} HIMF also displays a lower normalisation factor, though it remains consistent with ALFALFA 100 at $<1\sigma$ level. Figure \ref{fig:wedge} reveals that galaxies at higher Galactic latitudes within the Vela$-$\hi{} survey (orange and purple dots) are overall more sparsely distributed. This lower galaxy density likely contributes to the lower normalisation. Given the survey's relatively large sky coverage of ${\sim}200$ deg$^2$, such spatial inhomogeneities can significantly affect the inferred normalisation. 

The difference observed between the VSCL survey HIMFs likely reflects a combination of their underlying structures, survey geometry, and environmental effects. Although \hi{}-selected structures are generally more diffuse and extended over wider areas than those traced by optically selected samples, the wedge diagram in Fig. \ref{fig:wedge} shows that the light-blue dots (galaxies from the Vela$-$SMGPS survey) are densely distributed across the full latitude range of the survey, with the exception of an underdense region between $18000-22000$ \kms{} around $\ell \sim285^{\circ}$. As such, the elevated normalisation seen in Vela$-$SMGPS may well reflect the presence of these overdense structures. Because Vela$-$SMGPS probes a relatively narrow sky region known to host prominent LSS across multiple redshift intervals (see Figs. 19a and 19b in \citealt{Rajohnson2024}), it is particularly more susceptible to cosmic variance effects. Nevertheless, while the difference in normalisation is moderately significant (reaching $1.7\sigma$ with ALFALFA 100), the differences in the low-mass slope and knee mass remain below $1\sigma$, consistent with values reported for non-group, non-cluster environments like MIGHTEE. 

Finally, the combined sample Schechter function yields $\alpha = -1.14 \pm 0.07, \log (M^*_{\rm HI}/h^{-2}_{70}\rm M_{\odot}) = 9.82 \pm 0.05$, and $\Phi_* = 4.7 \pm 0.7 \times 10^{-3} ~ h_{70}^3$ Mpc$^{-3}$. The faint-end slope lies between the Vela$-$SMGPS and Vela$-$\hi{} values, agreeing with ALFALFA 100 within $1\sigma$. The knee mass is consistent within $1\sigma$ with HIPASS and MIGHTEE $1/V_{\rm max}$, though slightly lower ($<2\sigma$) than ALFALFA 100. The resulting normalisation factor $\Phi_*$ is in excellent agreement $(<1\sigma)$ with ALFALFA 100, HIPASS, and MIGHTEE $1/V_{\rm max}$, and is only slightly higher $(1.8\sigma)$ than that obtained using the MML-based value reported by \cite{Ponomareva2023}.

This agreement within $2\sigma$ uncertainties across all Schechter parameters with ALFALFA is particularly encouraging. With a wide survey footprint of 6501 deg$^2$, coverage out to $z<0.05$, and a sensitivity of approximately 2.4 \mJy{}, ALFALFA provides a large and representative sampling of different environments including the field galaxy population, as well as higher-density filaments and walls probed by our surveys. While HIPASS covers a much larger area of ${\sim}21000$ deg$^2$, its shallower sensitivity of 13 \mJy and lower redshift limit ($z < 0.042)$ restrict it primarily to the brightest \hi{} galaxies in the local Universe.

Although \cite{Ponomareva2023} preferred the $1/V_{\rm max}$ estimator because of its consistency with previous single-dish surveys, the MML method is generally favoured because it mitigates the impact of unknown LSS. It also avoids binning the data and provides a more robust recovery of the HIMF. The relatively elevated normalisation in the Vela$-$SMGPS, Vela$-$\hi{}, and the combined samples compared to the MML-based result may therefore be suggestive of the presence of overdensities within the survey volume. The MIGHTEE-\hi{} HIMF, however, is less representative of our samples despite probing a similar redshift range $(z \leq 0.084)$. The MIGHTEE-\hi{} Early survey covers only a small sky area of 4.8 deg$^2$, making it more susceptible to sampling particular environments. In addition, its galaxy population differs from that of our samples, with fewer low-mass galaxies represented.

In summary, the $\alpha - \log M^*_{\rm HI}$ distributions and HIMFs of the two Vela MeerKAT surveys are most closely aligned with ALFALFA and the $1/V_{\rm max}$ method of MIGHTEE, rather than HIPASS or the MML method. This overall consistency with established literature HIMFs provides evidence that our results are not strongly affected by the particular environments sampled by the surveys and supports the use of the ALFALFA HIMF as a baseline for the subsequent galaxy overdensity analysis associated with the VSCL. \\

\section{Overdensity estimation results of the walls of VSCL}\label{sec:overdensity}

The two \hi{} surveys presented above trace the extent of the VSCL across the most obscured region of the ZOA ($|b| \lesssim 7^{\circ}$). They reveal multiple signatures of the two large-scale walls previously identified at higher Galactic latitudes and support the presence of a dense core where the structures intersect (see Fig. \ref{fig:wedge} and Fig. 16 in \citealt{Rajohnson2024b}). The walls appear most prominently within $270^{\circ} \leq \ell \leq 279^{\circ}$ for wall W1 ($16000-19000$ \kms{}) and wall W2 ($19000-23000$ \kms{}).

To ensure uniformity, we adopt the common integrated flux completeness limit of $S_{int,\rm lim}=0.15$ Jy \kms{}, as determined from the Rauzy completeness test applied for the VSCL velocity range (see Section \ref{subsec:rauzy_completeness} and Appendix \ref{sec:Rauzy_appendix} for more details).  
This selection yields 233 galaxies. Restricting the sample to the sky region common to both surveys ($262^{\circ} \leq \ell \leq 284^{\circ}, -6.7^{\circ} \leq b \leq 6.2^{\circ}$) removes a further 18 galaxies, leaving a final complete sample of 215 galaxies for the overdensity analysis. 

The overdensity is defined in the standard way as the relative excess of the local density  $\rho$ over the mean cosmic density $\bar{\rho}$ (e.g. \citealt{Peebles1980}):
\begin{equation}\label{eq:overdensity_general}
    \delta = \frac{\rho - \bar{\rho}}{\bar{\rho}.}
\end{equation}
We estimate the overdensity of the complete VSCL sample using two independent methods based on galaxy \hi{} mass density ($\delta_M$) and galaxy number densities ($\delta_g$).

\subsection{Overdensity based on \textup{H}\,$\scriptstyle\mathrm{I}$ mass density}\label{subsec:mass_ov}
We estimate the \hi{} mass overdensity in the VSCL by comparing the \hi{} mass density in its two wall-like structures to the mean cosmic density derived from the ALFALFA 100 survey. The goal is to identify the locations of the density peaks associated with the Vela walls and/or core. 
We resample the survey into 12 sub-regions in Galactic coordinates, providing comparable survey volumes and selection effects. We derive the HIMF (using the 2DSWML estimator) for each region and compute the corresponding \hi{} mass overdensity, following the methods described in Appendix \ref{sec:himf_calc} and \ref{sec:app-ov-mass_density}.

\begin{figure*}
	\centering
    \includegraphics[width=\linewidth]{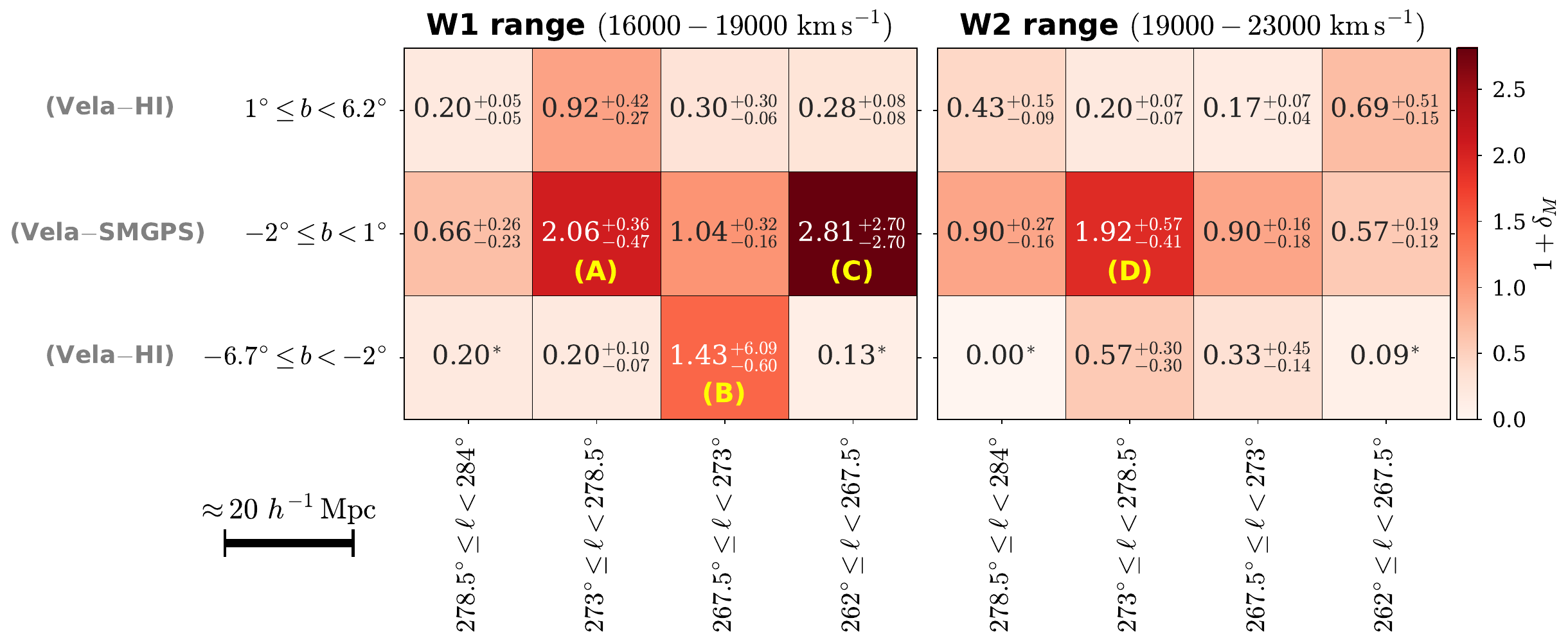}
	\caption{Colour-coding indicative of the increase in the ratio of the total \hi{} mass density measured from the blind \hi{} surveys relative to ALFALFA 100 across longitude, latitude, and the VSCL velocity range. The results for W1 are shown in the left panel and those for W2 in the right panel. The most overdense regions are indicated by yellow labels (A), (B), (C), and (D), while regions for which uncertainties could not be evaluated are marked with an asterisk ($*$). The approximate physical scale of the cells is indicated by the $20~h^{-1}\,$Mpc scalebar in the bottom left.}
	\label{fig:overdensity}
\end{figure*}

All twelve regions extend over a longitudinal width of $\Delta \ell = 5.5^{\circ}$ each (corresponding to an approximate physical scale of $20~h^{-1}\,$Mpc at the VSCL distance). The top four lie along the latitude range $1^{\circ}\leq b<6.2^{\circ}$, followed by four along the innermost ZOA ($-2^{\circ} \leq b<1^{\circ}$), and the remaining four below the GP ($-6.7^{\circ} \leq b<-2^{\circ}$; see both Figs. \ref{fig:wedge} and \ref{fig:overdensity}). Smaller mass bins of 0.15 dex are adopted in deriving their HIMFs to provide finer sampling of the HIMF within the restricted velocity interval ($19000 \leq cz \leq 23000$ \kms{}). The resulting \hi{} mass overdensity distribution at the distances of the two VSCL walls are shown in Fig. \ref{fig:overdensity}. Their uncertainty estimations are described in Appendix \ref{sec:uncertainty}.

In the nearby wall W1, three distinct overdense regions are identified in the \hi{} mass overdensity maps (see left panel of Fig. \ref{fig:overdensity}). We find region A with $(1+\delta_M)_{W1,A} = 2.06^{+0.36}_{-0.47}$, region B with $(1+\delta_M)_{W1,B} = 1.43^{+6.09}_{-0.60}$, and region C with $(1+\delta_M)_{W1,C} = 2.81^{+2.70}_{-2.70}$. At the higher velocity range, region D has the highest density with $(1+\delta_M)_{W2} = 1.92^{+0.57}_{-0.41}$ (see right panel of Fig. \ref{fig:overdensity}). It is located within the same region where we find overdensity A $(\ell \sim 275^{\circ})$ at the lower redshift of wall W1. This supports previous claim that the two VSCL walls may converge at low Galactic latitudes in the region $273^{\circ} \leq \ell < 278.5^{\circ}$ \citep{Kraan2017}, with W1 showing a slightly higher peak overdensity than W2.

Region B appears to trace the transitional area where the W1 filament bends towards higher longitudes ($\ell\sim 275^{\circ}-285^{\circ}$) and the higher velocities associated with W2 (see Fig. 17 in \citealt{Rajohnson2024b}). While a galaxy concentration is visible in the wedge diagram (Fig. \ref{fig:wedge}), this does not translate into a strong overdensity in W2, suggesting a structure that is more diffuse and broadened in velocity space across the two slices. Region C lies at the edge of the W1 filamentary structure (Fig. 19b, \citealt{Rajohnson2024}), consistent with it tapering off near $\ell{\sim}265^{\circ}$. Given the limited statistics and large uncertainties, the interpretations of region C remain tentative and require confirmation from deeper or more complete samples.

Overall, the \hi{} mass overdensity distribution supports the presence of two wall-like structures in VSCL, with $(1+\delta_M)_{W1} = 2.06^{+0.36}_{-0.47}$ and $(1+\delta_M)_{W2} = 1.92^{+0.57}_{-0.41}$. These results are broadly consistent with previous visual LSS studies of the Vela region \citep{Rajohnson2024, Rajohnson2024b} and with the recent hybrid reconstruction of \cite{Hollinger2026}. In particular, the hybrid `Vela-Banzi' analysis identifies two dominant overdensity cores at approximately $189\,h^{-1}\,$Mpc on either side of the GP. One above the GP ($\ell \approx 274.7^{\circ}, b \approx 11.3^{\circ}$), and one below it ($\ell \approx 267.9^{\circ}, b \approx -10.7^{\circ}$), with peak overdensities exceeding $\delta > 2.3$ ($1+\delta > 3.3$). Below this threshold, the structure becomes one contiguous connected structure, consistent with the more moderate mass overdensities measured in this work.

The lower overdensity amplitudes from the \hi{}-selected sample are not unexpected. As \hi{} selection predominantly traces gas-rich galaxies, which are less strongly clustered, they miss the gas-poor, early-type systems predominantly found in dense cores \citep[e.g.][]{Giovanelli1985, Boselli2006}. In contrast, peculiar velocity based reconstructions measure all types of galaxies as well as dark matter, 
and are therefore expected to reveal stronger density peaks. Our measurements therefore probe the extended, lower-density regions in the inner ZOA that connect to the main overdense cores, rather than the densest central regions of the VSCL. Nevertheless, the spatial correspondence in longitudes between the derived overdensities identified in regions A, D and B, and the cores reported by \cite{Hollinger2026} suggests that they belong to the same continuous LSS.

\subsection{Overdensity based on number density contrast}\label{subsec:num_ov}

\hi{} mass-based overdensity measurements (Section \ref{subsec:mass_ov}) provide a quantitative estimate of the overdensity with respect to the morphology of the galaxies that reside within these overdensities. They trace signatures of filaments and wall-like structures that are rich in the more massive spirals that our surveys can detect at these high-redshifts. However, they do not allow a precise determination of the overdensity peak locations and the spatial extent of \hi{}-detected structures of the VSCL given the extent of our survey across the inner ZOA, in relation to the full extent of the VSCL wall (see Vela-Banzi results, \citealt{Hollinger2026}). We therefore explored a complementary approach based on galaxy number counts to trace the spatial distribution of the structure and provide insight into the sub-structures within the VSCL. These sub-structures are not readily resolved by reconstruction methods (e.g. Vela-Banzi) because of the substantial smoothing applied to the reconstructed density field. 

Using this approach, we first characterise the three-dimensional volume probed by the 215 galaxies that are complete according to the Rauzy test at the VSCL distance, within the selected region ($262^{\circ} \leq \ell \leq 284^{\circ}; -6.7^{\circ} \leq b \leq 6.2^{\circ}; 16000 \leq cz \leq 23000$ \kms{}). 
This region encloses a volume of $V_{box} \simeq 4.44 \times 10^5~h^{-3} \, \rm Mpc^3$, corresponding to a sphere of equivalent radius of $r=47~h^{-1} \, \rm Mpc$. 
Given the approximate nature of this volume estimate, we adopt a conservative maximum scale of $r_{max}=40~h^{-1} \, \rm Mpc$ for our current analysis to also avoid edge effects. 

To identify the main density peaks within the inner VSCL region, we construct a three-dimensional galaxy overdensity field by evaluating a grid of cylindrical volumes centred on trial positions $(\ell_0,b_0,cz_0)$, sampled at intervals of $0.1^{\circ}$ in longitude and latitude and 500 \kms{} in velocity. We adopt cylindrical apertures rather than spherical ones to mitigate the effects of velocity dispersion along the line-of-sight, which can artificially underestimate galaxy counts in dense environments. While neither geometry fully captures the complex morphology of the VSCL, the cylindrical approach provides a more robust representation of structures. 

At each trial position, galaxies are selected within a cylindrical volume of fixed depth $\Delta(cz) = 1000$ \kms\ and an initial projected radius of $r = 2\,h^{-1}\,$Mpc, which is then progressively expanded out to $r_{max}=40~h^{-1} \, \rm Mpc$. The mean galaxy number density, $\bar{\rho}$, is estimated from the total number of galaxies above the completeness limit divided by the volume of a cylinder with the same depth and a radius of $40~h^{-1} \, \rm Mpc$.

We compute the enclosed galaxy density as a function of radius, $\rho(r)$, by estimating the number of galaxies contained in the cylinders, and derive the cumulative overdensity profile ($1+\delta_g(r)=\rho(r)/\bar{\rho}$). Uncertainties are estimated using bootstrap resampling ($niter = 10000$, see Appendix \ref{sec:uncertainty}), from which asymmetric 95\% confidence intervals are derived. To characterise the overdensity at a given trial position, we adopt the median value of the overdensity profile, $\widetilde{(1+\delta_{g})}$. 

\begin{figure}
\centering    \includegraphics[width=\linewidth]{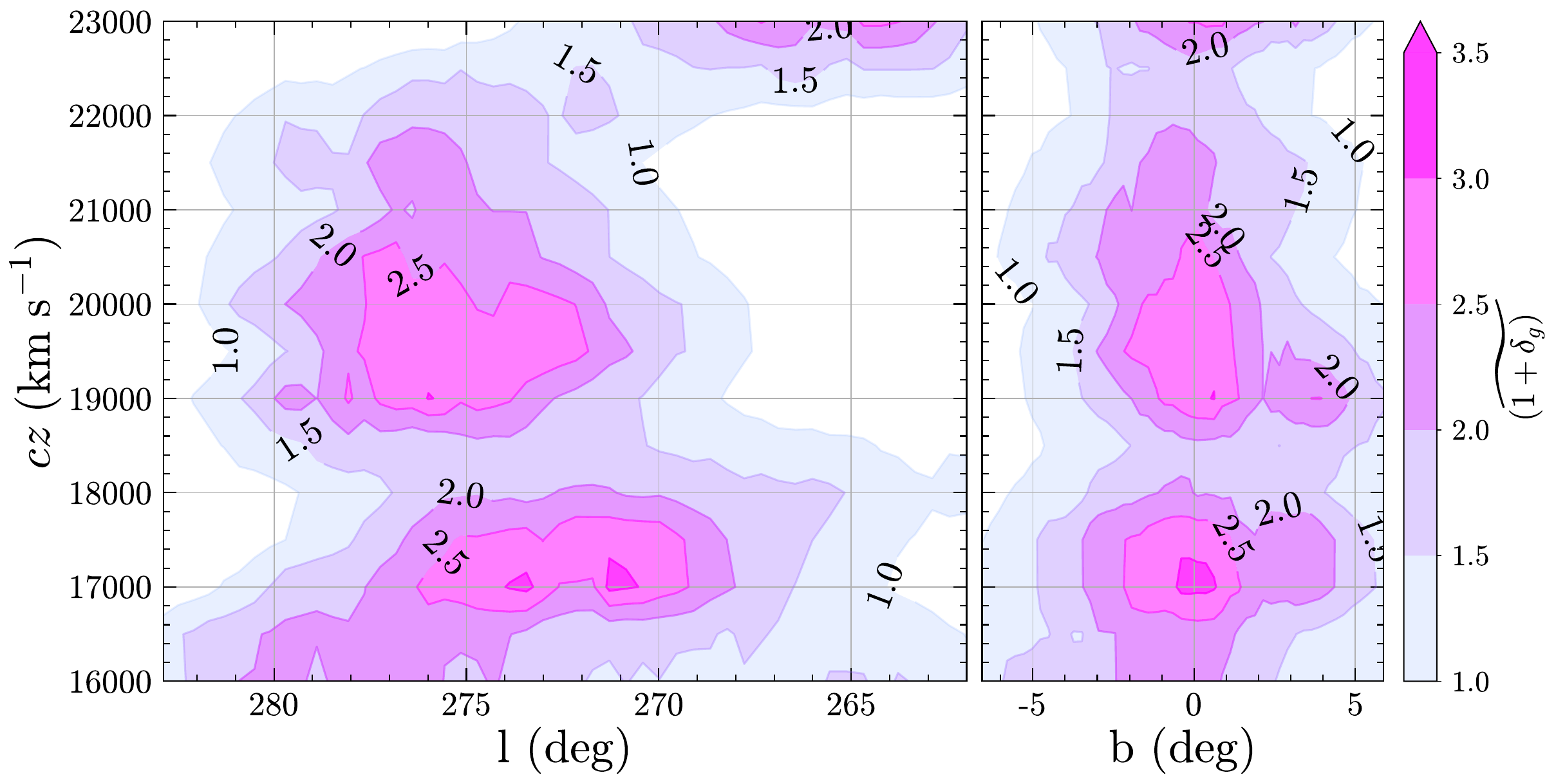}
    \caption{Projected views of the median galaxy overdensity field of VSCL, derived from cylindrical counts with velocity height of 1000 \kms{}. The circular base is defined in $(\ell,b)$ and increases with radius up to $40~h^{-1}\,$Mpc. Left: projection onto the Galactic longitude - velocity plane; right: projection onto the Galactic latitude-velocity plane. Colour contours indicate overdensities relative to the mean density, spaced at intervals of 0.5.}
	\label{fig:2D maps l and b}
\end{figure}

Repeating this procedure across the full $(\ell, b, cz)$ grid yields a three-dimensional overdensity field. The resulting values are interpolated onto a regular $50\times50$ pixel mesh to construct a 3D overdensity cube. A detailed description of the overdensity calculation is provided in Appendix \ref{sec:app-ov-number_density}, while the corresponding 2D and 3D distributions are shown in Figs. \ref{fig:comparison_profiles} and \ref{fig:comparison_profiles_3D}. For visualisation purposes, the cube is further collapsed into longitude-velocity and latitude-velocity projections (Fig. \ref{fig:2D maps l and b}) by taking the maximum density along the unused spatial axis. 

The projected maps of the median galaxy overdensity field reveal a prominent large-scale overdense structure at the density contour $\widetilde{1+\delta_{g}} > 1.5~(\mathrm{or}~\widetilde{\delta_{g}} > 0.5)$, within which two distinct overdensity peaks become apparent at $\widetilde{1+\delta_{g}} > 2.0~(\widetilde{\delta_{g}} > 1.0)$ and $\widetilde{1+\delta_{g}} > 2.5~(\widetilde{\delta_{g}} > 1.5)$. A similar pattern is observed in the Vela-Banzi streamlines, although they reach density contrasts above $\delta > 2$ and $\delta > 2.3$, respectively. 

At $\widetilde{1+\delta_{g}} > 2.5$, two wall-like structures emerge with well-defined spatial extents. The first, associated with the W1 component, spans $269.2^{\circ} \lesssim \ell \lesssim  -275.3; -2.2^{\circ}\lesssim b \lesssim 1.4^{\circ}; 16750 \lesssim cz \lesssim  17750$ \kms{}. The second is located at slightly higher velocities (W2), covering $271.8^{\circ} \lesssim \ell \lesssim 277.8^{\circ}; -2.2^{\circ} \lesssim b \lesssim 1.4^{\circ}; 18800 \lesssim cz \lesssim 20650$ \kms{}. These structures are unlikely to arise from edge effects, as their boundaries vary spatially and in velocity rather than tracing fixed velocity limits. 

\begin{figure*}
\centering
    \subfigure{\includegraphics[width=0.8\linewidth]{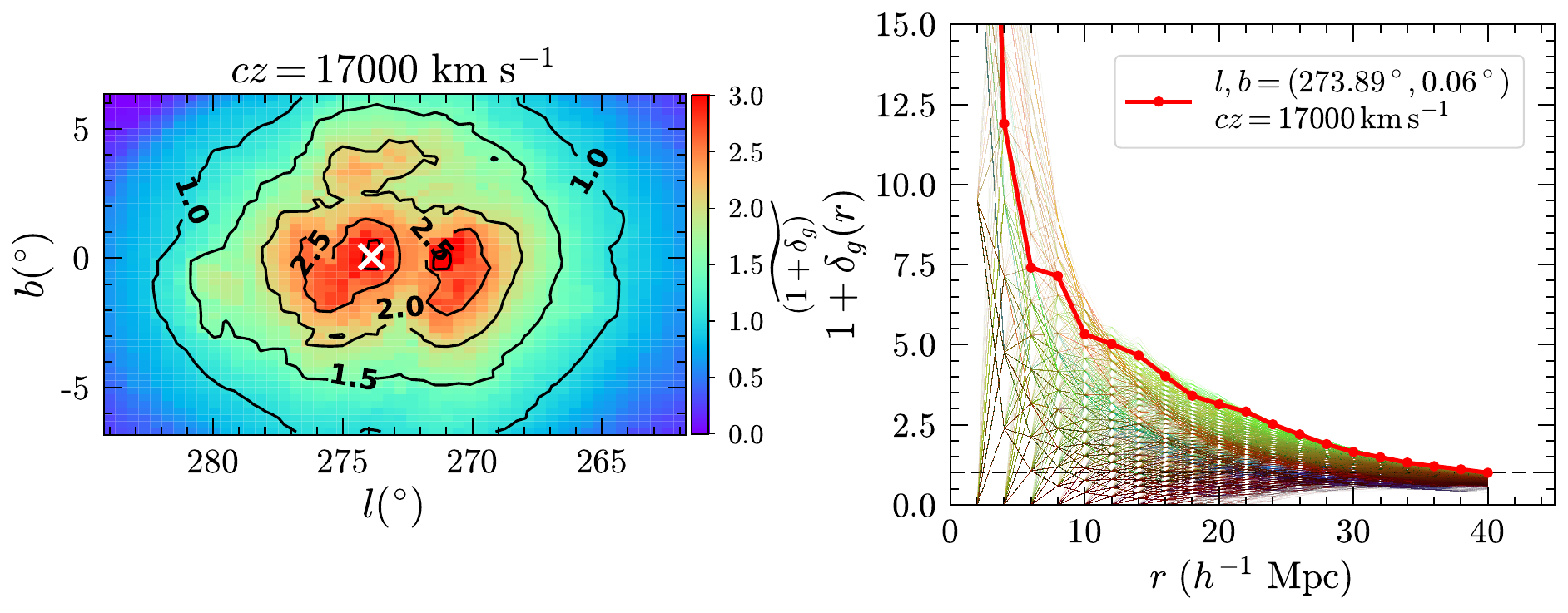}} 

    \subfigure{\includegraphics[width=0.8\linewidth]{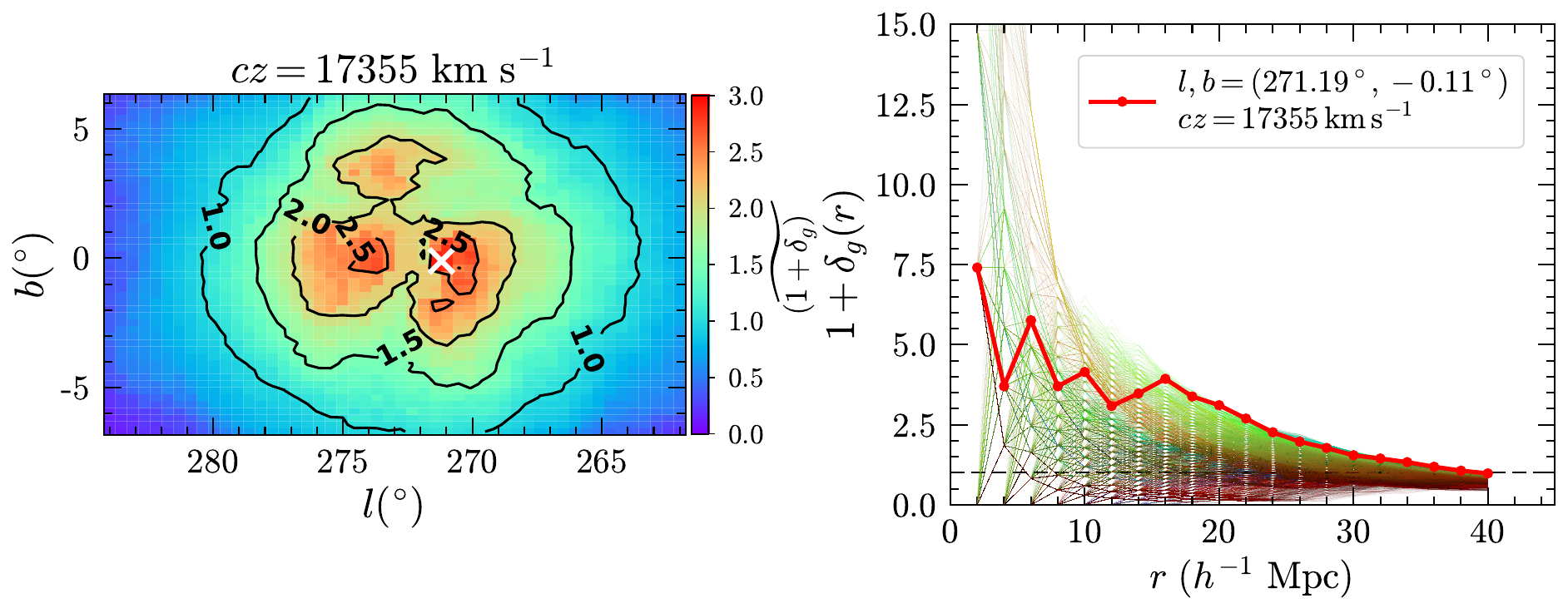}}

    \subfigure{\includegraphics[width=0.8\linewidth]{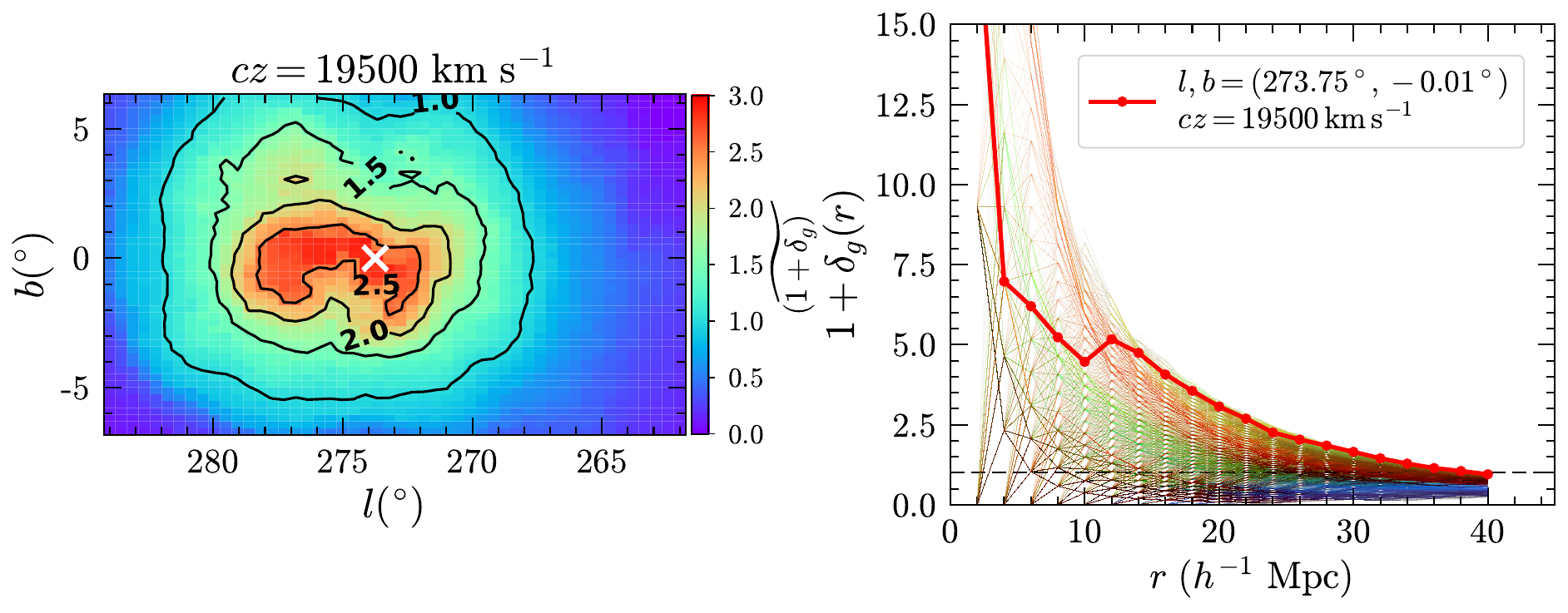}} 

    \caption{Left panels: Maps of the median galaxy overdensity at fixed velocity slices corresponding to the three peak regions in the VSCL. Each pixel in the $(\ell,b)$ grid is computed by counting galaxies within cylindrical volumes of height 1000 \kms{} and circular bases with radii up to $40~h^{-1}$ Mpc centred on that position, with the median overdensity used to define the final overdensity value at the pixel scale. The white cross marks the location of the highest overdensity. Right panels: The corresponding cumulative radial overdensity profiles out to $40~h^{-1}$ Mpc for each pixel. Thin curves represent individual positions' profile, while thick red curves highlight the profiles at the peak-overdensity locations. From top to bottom, the rows correspond to the three highest overdensity peaks at $17000$, $17355$, and $19500$ \kms{}.}
	\label{fig:3D overdensity slice}
\end{figure*}
    
We identify three peak overdensities satisfying $\widetilde{1+\delta_{g}} > 2.8$ with a detection score above 0.9 (See Appendix \ref{sec:ov_peak} for more details). Two peaks lie within the W1 range, straddling the GP:
\begin{enumerate}[label=\arabic*), leftmargin=*, labelsep=0.5em, nosep]
    \item $(\ell, b)=273.89^{\circ},0.06^{\circ};~cz=17000$ \kms{}, $\widetilde{(1+\delta_g)}=3.03$,
    \item $(\ell, b)=271.19^{\circ},-0.11^{\circ};~cz=17355$ \kms{}, $\widetilde{(1+\delta_g)}=2.89$. 
\end{enumerate}
The third peak is located at the onset of the W2 structure: 
\begin{enumerate}[label=\arabic*), leftmargin=*, labelsep=0.5em, nosep]
    \setcounter{enumi}{2}
    \item $(\ell, b)= 273.75^{\circ}, -0.01^{\circ};~cz=19500$ \kms{}, $\widetilde{1+\delta_{g}} = 2.88$.
\end{enumerate}
The position of this third peak is in very close agreement with one of the core of the Vela-Banzi overdensity, suggesting that the structures traced here form part of a larger structure, and reinforce the scenario in which matter flows between the two principal Vela-Banzi cores visible as \hi{} overdensity peaks in our dataset.  
The locations of these peaks are marked by a white cross in the smoothed 2D overdensity slice in the left panel of Fig. \ref{fig:3D overdensity slice}. Overdensity contours of $\widetilde{1+\delta_g} = 1$ to the maximum value are shown in steps of 0.5. The corresponding radial overdensity profiles of the three peaks (see right panel of Fig. \ref{fig:3D overdensity slice}) show a general decline with radius, approaching the mean density at large scales. The transition to a clearly overdense structure occurs at radii of ${\sim} 22\,h^{-1}\,$Mpc, while the extended envelope remains detectable out to $40\,h^{-1}\,$Mpc where $1+\delta_g \sim 1$. 

\subsubsection{Discussion}\label{subsec:superclusters_comp}

Having identified the main density peaks associated with the walls of VSCL, we now estimate the total enclosed mass within our surveyed volume using the formalism presented in \cite{Gramann2015} (see Appendix \ref{sec:supercluster mass}). We additionally apply this method separately to the two distinct overdense structures identified in Fig. \ref{fig:2D maps l and b}. This approach assumes that superclusters can be represented by spherical volumes, allowing the observed overdensity field to be converted into an effective enclosed mass within a characteristic radius. Although in reality they are considerably more complex, often consisting of multi-branching structures with interconnected filaments rather than simple spherical systems, this approximation provides a consistent framework to estimate their characteristic volume and mass. Therefore, it enables a meaningful comparison between the VSCL structures and those reported in previous studies. 

From the cumulative radial overdensity profiles of the three peak regions shown in the right panel of Fig. \ref{fig:3D overdensity slice}, we define the characteristic extent of VSCL in the inner ZOA as the radius at which the overdensity profile reaches the cosmic mean density (i.e. $\delta = 0,$ or $1+\delta=1$). Using this definition, we find that VSCL extends to approximately $40\,h^{-1} \, \rm Mpc$. This corresponds to only ${\sim}20$\% of the volume occupied by the Vela-Banzi structure, for which a characteristic radius of $R \sim 70\,h^{-1} \, \rm Mpc$ was adopted by \cite{Hollinger2026} under a spherical approximation. However, the full structure is expected to extend considerably farther, as its density gradually reaches the average cosmic density at about $100\,h^{-1} \, \rm Mpc$. Despite this limited coverage, the inner ZOA region contains an average enclosed mass of $2.2 \times 10^{16} \, h^{-1}\,\rm M_{\odot}$, or $2.9 \times 10^{16} \, \rm M_{\odot}$ assuming $H_0 = 74.6 \, \rm km\,s^{-1}\,Mpc^{-1}$ for comparison with \cite{Hollinger2026}. This corresponds to approximately 10\% of the total mass estimated for Vela-Banzi ($28.1 \times 10^{16} \, \rm M_{\odot}$).

\cite{Hollinger2026} also identified Vela-Banzi as a double-core structure, although the two components were combined into a single structure when applying the $\delta > 1.5$ isodensity contour. Within the inner ZOA, however, the overdense region separates into two distinct components at the same overdensity level (see the magenta regions with $1+\delta>2.5$ in Fig. \ref{fig:2D maps l and b}). We identify these two components as W1 and W2. For W1, we use the average volume enclosed by the overdensity profiles of the two lower-velocity density peaks at $cz=17000$ and $cz=17355$ \kms{}, yielding an estimated mass of $0.9 \times 10^{16} \, h^{-1}\,\rm M_{\odot}$ ($1.25 \times 10^{16} \, \rm M_{\odot}$). For W2, which is associated with a single density peak, we measure a mass of $0.8 \times 10^{16} \, h^{-1}\,\rm M_{\odot}$ ($1.15 \times 10^{16} \, \rm M_{\odot}$). Both structures occupy a similar volume of approximately $0.5 \times 10^{5} \,h^{-3} \rm Mpc^3$ ($R \sim 22\,h^{-1} \, \rm Mpc$), with W1 being marginally larger than W2. Together, they contain a combined mass of $2.4 \times 10^{16} \, \rm M_{\odot}$ at $H_0 = 74.6 \, \rm km\,s^{-1}\,Mpc^{-1}$. At the same overdensity threshold, W1 and W2 account for approximately 34\% of the total mass ($7 \times 10^{16} \, \rm M_{\odot}$) and 41\% of the volume ($2.1 \times 10^{5} \,h^{-3} \rm Mpc^3$) of the Vela-Banzi double-core region. Their mass-to-volume ratio is therefore approximately 83\% of that measured for the complete double-core structure. Furthermore, approximately 80\% of the mass enclosed within the inner ZOA region at $\delta > 0$ region is contained within these two dominant overdensities, highlighting that the mass distribution is strongly concentrated in dense structures embedded within extended walls.  

When compared with other well-known supercluster cores and LSS, following a similar approach to that presented in Table 1 of \cite{Hollinger2026}, the measured mass within the $\delta > 0$ region is approximately 3.5 times lower than the core of the Shapley supercluster, but exceeds the masses measured for several prominent structures, including the cores of Pisces, Perseus, and Laniakea. It is also more than three times as massive as the Coma cluster. These comparisons should, however, be interpreted with caution, as they are intended only to provide a broad reference and do not imply direct equivalence to the structures, which are defined using different tracers, selection criteria, and spatial definitions. In our case, the inner VSCL overdensity is estimated exclusively from \hi{} detections and traces the connection between the two dominant cores of the Vela-Banzi structure. 

\hi{} is known to primarily trace gas-rich, star-forming galaxies, while its abundance is strongly reduced in dense environments, such as the cores of galaxy clusters \citep[e.g.][]{Giovanelli1985, Boselli2006}. As a result, \hi{}-selected samples can systematically under-represent the densest environments and the most-massive early-type galaxies. This limitation is further exacerbated by the location of VSCL within the ZOA, where multi-wavelength information of galaxies is highly incomplete. Nevertheless, the high-overdensities recovered from the \hi{} census indicate the presence of very massive walls. If an additional dense core is present within the region, we would expect it to host a massive galaxy cluster that would likely be poorly traced in \hi{}. The recovery of these prominent overdense structures from an \hi{}-selected census demonstrates that \hi{} surveys can effectively trace the main peaks of the underlying LSS and not only their lower-density outskirts. The derived masses should therefore be regarded as conservative estimates, representing lower limits to the total mass contained within these structures.

\section{Conclusions}\label{sec:summary}
We present the first systematic interferometric measurement of the HIMFs of galaxies in the ZOA over the redshift range $0\leq z \leq 0.08$, using direct \hi{} detections from two blind MeerKAT surveys: 
Vela$-$SMGPS and Vela$-$\hi{}. Together, these surveys provide unprecedented coverage of a previously inaccessible 332 deg$^2$ region of the GP associated with the VSCL, spanning $260^{\circ} \leq \ell \leq 290^{\circ}$ and $-6.7^{\circ} \leq b \leq 6.2^{\circ}$, in which 1546 sources were initially detected. After applying completeness and noise selection criteria, the two individually selected samples comprises 873 galaxies, including 540 from Vela$-$SMGPS and 333 from Vela$-$\hi{}. 

Using the 2DSWML method, we derive Schechter function parameters for both surveys. For Vela$-$SMGPS, we obtain: 
\begin{itemize}[nosep, leftmargin=1em]
    \item $\alpha = -1.25 \pm 0.06$, $\log_{10}(M^*_{\rm HI}/h_{70}^{-2} \rm M_{\odot}) = 9.89 \pm 0.05$, $\phi_* = (6.8 \pm 1.1) \times 10^{-3} \, h_{70}^3 \, \rm Mpc^{-3}\,dex^{-1}$.
\end{itemize}
For Vela$-$\hi{}, we get: 
\begin{itemize}[nosep, leftmargin=1em]
    \item $\alpha = -1.08 \pm 0.09$, $\log_{10}(M^*_{\rm HI}/h_{70}^{-2} \rm M_{\odot}) = 9.82 \pm 0.06$, $\phi_* = (3.6 \pm 0.7) \times 10^{-3} \, h_{70}^3 \, \rm Mpc^{-3}\,dex^{-1}$.
\end{itemize}
Combining the two surveys, we obtain a HIMF with $\alpha = -1.14 \pm 0.07$, $\log_{10}(M^*_{\rm HI}/h_{70}^{-2} \rm M_{\odot}) = 9.82 \pm 0.05$, and $\phi_* = (4.7 \pm 0.7) \times 10^{-3} \, h_{70}^3 \, \rm Mpc^{-3}\,dex^{-1}$.

Both individual HIMFs and their combined measurement are broadly consistent with the ALFALFA 100 reference HIMF within ${\sim}2\sigma$ statistical uncertainties. Vela$-$SMGPS shows agreement at the $1\sigma$ level for both the slope and knee mass, whereas Vela$-$\hi{} exhibits a slightly flatter low-mass slope and lower normalisation, likely reflecting the different underlying structures sampled by the two survey, while remaining statistically consistent with previous measurements. The combined HIMF yields an intermediate faint-end slope, with both the slope and normalisation consistent with ALFALFA 100 within $1\sigma$, and the knee mass within $2\sigma$. This demonstrates the robustness of MeerKAT observations in recovering an unbiased census of the gas-rich galaxy population even through the most heavily obscured regions behind the Milky Way Plane.

We exploit the multi-branching structure of the VSCL to identify and quantify the density contrast of its two principal walls, as well as the overall obscured structure. Using the ALFALFA HIMF as the reference mean density, our \hi{} mass density measurements indicate that both walls likely intersect the GP within $273^{\circ} \leq \ell < 278.5^{\circ}$ and $ -2^{\circ} \leq b < 1^{\circ}$. We measure mass overdensities of $1+\delta_M = 2.06^{+0.36}_{-0.47}$ for W1 and $1+\delta_M = 1.92^{+0.57}_{-0.41}$ for W2. Although these estimates are restricted to galaxies with \hi{} masses of $10^{9.3} \leq M_{\rm HI} \leq 10^{10.6} ~h_{70}^{-2}\, \rm M_{\odot}$, they are consistent with previous studies from \cite{Rajohnson2024, Rajohnson2024b}, identifying W2 as a slightly more diffuse yet significant component of the VSCL. 

Galaxy number density provides a more precise tracer of the locations and extent of the densest structures throughout the surveyed volume. We identify three peaks with overdensities reaching $1+\delta \approx 3$, two associated with W1:
\begin{itemize}[nosep, leftmargin=1em]
    \item $(\ell_1, b_1, cz_1 = 273.89^{\circ}, 0.06^{\circ}, 17000$ \kms{}),
    \item $(\ell_2, b_2, cz_2 = 271.19^{\circ}, -0.11^{\circ}, 17355$ \kms{}),
\end{itemize}
and one associated with W2:
\begin{itemize}[nosep, leftmargin=1em]
    \item $(\ell_3, b_3, cz_3 = 273.75^{\circ}, -0.01^{\circ}, 19500$ \kms{}).
\end{itemize}
The obscured inner VSCL spans a spherical region of radius ${\sim}40 \, h^{-1}\,\rm Mpc$ (under the assumption of a spherically distributed mass), containing $2.2 \times 10^{16}~h^{-1} \, \rm M_{\odot}$ of excess mass above the cosmic mean ($\delta = 0)$. Restricting the analysis to overdensities with $\delta > 1.5$ reveals a two-component morphology in excellent agreement with the Vela-Banzi reconstruction, demonstrating that the two \hi{}-detected overdensities form the continuous low-latitude extension of the more extended Vela-Banzi structure.

Although our measurements represent lower limits due to the intrinsic \hi{}-selection bias, they recover the same dominant mass concentrations inferred from the hybrid method. The obscured VSCL mass accounts for only ${\sim}10$\% of the total mass inferred by Vela-Banzi, yet approximately 80\% of this \hi{}-traced mass is concentrated within the two principal overdensities. These regions reach average galaxy number densities comparable to those of the Vela-Banzi double core, despite only containing 34\% of its reconstructed mass.

This remarkable agreement demonstrates that blind \hi{} surveys can successfully recover the dominant mass concentrations within the inner ZOA. They therefore provide an essential, complementary, and independent tracer of the underlying LSS and should play an important role in future cosmic-flow studies, where their contributions cannot be neglected despite their preferential selection of gas-rich galaxies. The combination of \hi{} redshifts with peculiar-velocity surveys, particularly within the heavily obscured inner GP, as demonstrated by the first hybrid reconstruction presented in \cite{Hollinger2026}, offers a unique opportunity to improve our understanding of the local mass distribution and constrain the bulk flow of the Universe. 

\begin{acknowledgements}
We would like to thank M.~J.~Hudson and M.~J.~Jones for useful discussions. SHAR was supported by the South African Research Chairs Initiative of the Department of Science and Technology and National Research Foundation. SHAR acknowledges financial support from the University of Cape Town Postgraduate Publication Incentive Grant (PPI), the L'Oreal-UNESCO For Women in Science programme, and the IAU Gruber Foundation Fellowship. SHAR is grateful for the warm hospitality received during the research visits at the International Centre for Radio Astronomy Research (ICRAR) at The University of Western Australia, and at The University of Queensland. S.K. acknowledges support from the Department of Atomic Energy (DAE), Government of India, through the project “Next Generation Instrumentation for Radio Astronomy” (UID: RTI4017).
The MeerKAT telescope is operated by the South African Radio Astronomy Observatory, which is a facility of the National Research Foundation, an agency of the Department of Science and Innovation. We acknowledge the use of the ilifu cloud computing facility,\footnote{www.ilifu.ac.za} a partnership between the University of Cape Town, the University of the Western Cape, Stellenbosch University, Sol Plaatje University and the Cape Peninsula University of Technology. The ilifu facility is supported by contributions from the Inter-University Institute for Data Intensive Astronomy (IDIA – a partnership between the University of Cape Town, the University of Pretoria and the University of the Western Cape), the Computational Biology division at UCT and the Data Intensive Research Initiative of South Africa (DIRISA).
\end{acknowledgements}

\bibliography{reference}
\bibliographystyle{aa} 

\begin{appendix}
\section{Rauzy completeness test}\label{sec:Rauzy_appendix}
The Rauzy completeness test is a statistical method used to evaluate whether a galaxy sample is complete for a given flux limit. Each trial integrated-flux limit $F_{\rm bin}$ is gradually increased over the course of the test. All galaxies within the survey volume brighter than that limit (i.e. with $S_{\rm int} \geq F_{\rm bin}$) are selected (see \citealt{Zwaan2004} for a detailed description), and its completeness statistic
\begin{equation}
    T_c = \frac{\sum_{i=1}^{N_{\rm gal}} (\zeta_i - 0.5)}{\left( \sum_{i=1}^{N_{\rm gal}} V_i \right)^{1/2}},
\end{equation}
computed. For each galaxy $i$,
\begin{equation}
\begin{cases}
\zeta_i = \frac{r_i}{n_i + 1}, \rm {and,} \\
V_i = \frac{n_i - 1}{12 (n_i + 1)},
\end{cases}
\end{equation}
\noindent
where $\zeta_i$ is uniformly distributed between 0 and 1, and $V_i$ is its corresponding variance. Here, $r_i$ is the number of galaxies with $M_{\rm HI} \geq M_{\mathrm{HI},i}$ and $D \leq D_i$, and $n_i$ is the number of galaxies with $M_{\rm HI} \geq M_{\mathrm{lim},i}$ and $M_{\rm HI} \geq M_{\mathrm{HI},i}$ and $D \leq D_i$. $D_i$ is the distance at which the galaxy $i$ was detected, and $M_{\mathrm{lim},i}$ is the \hi{} mass of the most massive galaxy that would remain detectable at that distance for the chosen flux limit. These masses are computed from:
\begin{subequations}
\begin{align}
\log M_{\mathrm{HI},i} &= \log(D_i^2 \times S_{\mathrm{int},i}), \\
\log M_{\mathrm{lim},i} &= \log(D_i^2 \times F_{\rm bin}).
\end{align}
\end{subequations}

\noindent
The statistic $T_c$ can be computed using either the integrated flux or the mean flux density, depending on galaxy linewidth. At a given integrated flux, narrow-line galaxies are easier to detect, whereas broad-line galaxies require higher baseline stability because their signal is spread over multiple channels. For statistically complete samples, $T_c$ is expected to follow a Gaussian distribution with zero mean and unit variance, while incomplete samples show a systematic shift towards negative values. In practice, we select the flux limit for which the $T_c$ profile is steep and approaches zero most rapidly with increasing flux, indicating full completeness, while maximising the number of galaxies included in the sample. 

\begin{figure}
	\centering
    \includegraphics[width=\linewidth]{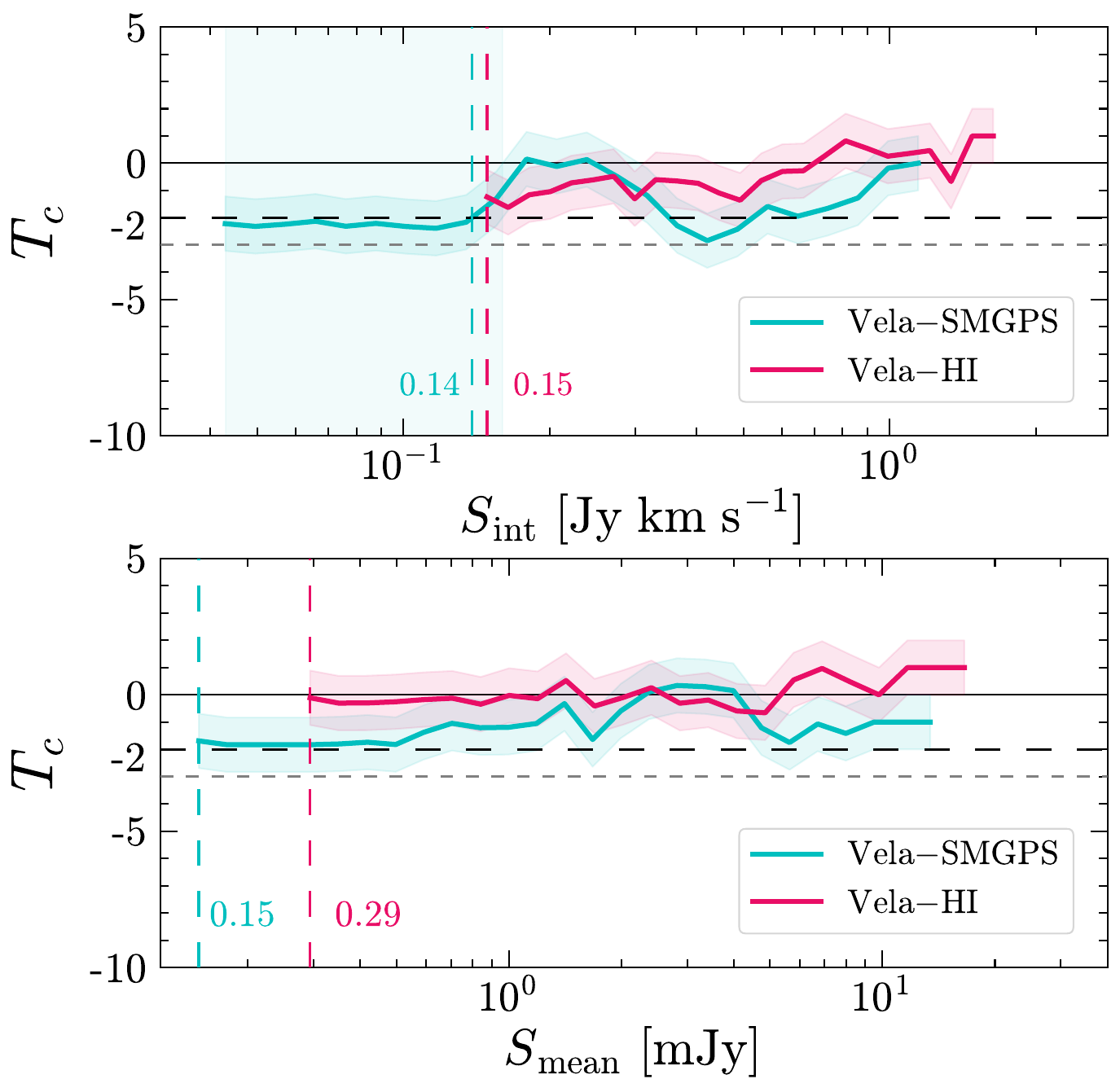}
	\caption{Rauzy completeness statistic $(T_c)$ for Vela Supercluster galaxies ($cz=16000-23000$ \kms{}) in the Vela$-$SMGPS (cyan) and Vela$-$\hi{} (magenta) samples.}
	\label{fig:Rauzy_completeness_vscl}
\end{figure} 

\section{Derivation of the \HI{} mass function}\label{sec:himf_calc}

The \hi{} mass function (HIMF), $\Phi (M_{\rm HI})$,  quantifies the average number density of galaxies per logarithmic \hi{} mass interval within a given volume, expressed in units of $h_{70}^3 ~ \rm Mpc^{-3}$: 
\begin{equation}
    \Phi (M_{\rm HI}) = \frac{\mathrm{d}N_{\rm gal}}{\mathrm{d}V \, \mathrm{d}\log_{10} (M_{\rm HI})}.
\end{equation}
Here, $\mathrm{d}N_{\rm gal}$ represents the mean count of galaxies within a volume $\mathrm{d}V$ having \hi{} masses within a small range around $M_{\rm HI}$. This makes it a powerful estimator of the local galaxy density and it is commonly parameterised by a `Schechter function' \citep{Schechter1976}. The Schechter form has been widely used to model galaxy luminosity and mass functions across multiple wavebands \citep[e.g.][]{Marzke1998,Loveday2000} and is given by:
\begin{equation}\label{eq:schechter}
    \Phi (M_{\rm HI}) = \ln{10}\,\Phi_* \left( \frac{M_{\rm HI}}{M^*_{\rm HI}} \right)^{(\alpha + 1)} e^{-\frac{M_{\rm HI}}{M^*_{\rm HI}}} ,
\end{equation}
where $\alpha$ is the low-mass-end slope, $M^*_{\rm HI}$ is the characteristic (knee) \hi{} mass marking the point where the function drops off exponentially at the high-mass end, and $\Phi_*$ sets the overall normalisation.\\ 

\noindent
Survey sensitivity limits prevent the detection of all galaxies -- especially low-mass systems at larger distances -- so the observed number count must be corrected for selection bias. Each galaxy is therefore weighted by the maximum volume over which it could be detected, as set by the survey completeness limits (determined in Section \ref{subsec:rauzy_completeness} and Appendix \ref{sec:Rauzy_appendix}). 
Two standard approaches for estimating these volumes and correcting for selection effects are the $V_{\rm max}$ \citep{Schmidt1968} and the effective volume $V_{\rm eff}$ \citep{Efstathiou1988,Zwaan2003,Zwaan2005} method, corresponding to the $1/V_{\rm max}$ and two-dimensional stepwise maximum likelihood (2DSWML) estimators, respectively.\\

\noindent
The 2DSWML method (also known as the $1/V_{\rm eff}$ method) provides a density-independent way of estimating the HIMF. By modelling the shape of the bivariate distribution rather than absolute galaxy counts, it mitigates the impact of LSS and cosmic variance. The method describes the joint distribution of \hi{} mass $M = \log M_{\rm HI}$ and \hi{} linewidth $W = \log w_{50}$, partitioned into mass bins $j$ and width bins $k$. The maximum-likelihood estimate of the number density of galaxies in each bin, $\Phi_{jk}$, given by \cite{Martin2010}:
\begin{equation}\label{eq:2dswml}
    \Phi_{jk} = \frac{n_{jk}}{\sum_{i} \frac{H_{ijk}}{\sum_{m} \sum_{n} H_{imn} \Phi_{mn}}},
\end{equation}
where $n_{jk}$ is the number of galaxies observed in bin $(j,k)$, and $H_{ijk}$ is the fraction of that bin within which galaxy $i$ would remain detectable. $H_{ijk} = 1$ indicates that 100\% of the bin is accessible, whereas $H_{ijk} = 0$ indicates that no part of the bin is accessible. Following \cite{Zwaan2003}, $H_{ijk}$ is defined as:
\begin{equation}\label{sec:Hijk}
    H_{ijk} = \frac{1}{\Delta M \Delta W} \int_{W=W_k - \Delta W/2}^{W^+} \int_{M = M^-}^{M_j + \Delta M/2} dM dW,
\end{equation}
where $M_j$ and $W_k$ are the central values of the mass and linewidth bins $(j,k)$, $M_j^{\pm}=M_j \pm \Delta M/2$, and $W_k^{\pm}=W_k \pm \Delta W/2$ define the lower and upper edges of each bin. 

For an \hi{} source at a distance ($D_i$), its observed peak flux density scales proportionally with its \hi{} mass and inversely with its \hi{} linewidth. Consequently, at a fixed linewidth, more massive galaxies are easier to detect: inside the mass bin $j$, the detectable region starts from the lower \hi{} mass limit ($M^-$), and fills upwards to the upper edge of the bin ($M_j^+$). Conversely, at a fixed \hi{} mass, galaxies with narrower linewidths are easier to detect: inside the width bin $k$, the detectable region starts at the lower edge of the bin ($W_k^-$), and fills upwards only until it hits the upper \hi{} linewidth limit ($W^+$). $M^-$ and $W^+$ are given by: 
\begin{align}
    M^- = \mathrm{max}[M_j^-, ~\mathrm{min}(M_j^+, M_{\mathrm{lim},i})],\\
    W^+ = \mathrm{min}[W_k^+, ~\mathrm{max}(W_k^-, W_{\mathrm{lim},i})],
\end{align}
where $M_{\mathrm{lim},i}(W)$ and $W_{\mathrm{lim},i}(M)$ denote the minimum detectable mass at a given \hi{} linewidth $W$ and the maximum detectable linewidth at a given \hi{} mass $M$ for galaxy $i$, respectively. Both thresholds are governed by the survey limit $S_{\rm lim}$ and its observed flux $S_i$. 
Evaluating these limits at the lower and upper edges of the corresponding bins yields:

\begin{align}
    M_{\mathrm{lim},i}^{\pm} (W_k^\pm) = M_i + \log(S_{\rm lim}/S_i) - W_i + W_k^\pm, ~ \mathrm{and},\\
    W_{\mathrm{lim},i}^{\pm} (M_j^\pm) = W_i - \log(S_{\rm lim}/S_i) - M_i + M_j^\pm.
\end{align}

\noindent
Using these limits, if the lowest-mass source within the bin lies above the minimum detectable mass at the upper linewidth edge ($M_{j}^- \geq M_{\mathrm{lim},i}^+$), the bin is completely accessible. Conversely, if even the highest mass source within the bin lies below the minimum detectable mass, this leaves the entire bin inaccessible. When the detection boundary crosses the bin, $H_{ijk}$ represents the fraction of the bin area above the boundary ($0< H_{ijk}< 1$). Consequently, the expression for $H_{ijk}$ reduces 
to the following analytical form:\\
\begin{math}
H_{ijk}=\left\{
\begin{array}{ll}
    1, & \mathrm{if} ~M_{j}^- \geq M_{\mathrm{lim},i}^+~, \\
    \frac{(M_{j}^+ - M_{\mathrm{lim},i}^-)^2}{2 \Delta M \Delta W}, & \mathrm{if} ~ M_{\mathrm{lim},i}^- < M_{j}^+ < M_{\mathrm{lim},i}^+ ~,\\
    \frac{2 M_{j}^+ - M_{\mathrm{lim},i}^+ - M_{\mathrm{lim},i}^-}{2 \Delta M}, & \mathrm{if} ~ M_{j}^- \leq M_{\mathrm{lim},i}^- ~\mathrm{and}~ M_{j}^+ \geq M_{\mathrm{lim},i}^+~, \\
    1 - \frac{(M_{\mathrm{lim},i}^+ - M_{j}^-)^2}{2 \Delta M \Delta W}, & \mathrm{if} ~ M_{\mathrm{lim},i}^- \leq M_{j}^- < M_{\mathrm{lim},i}^+ ~, \\
    0, & \mathrm{if} ~M_{j}^+ \leq M_{\mathrm{lim},i}^-; ~\mathrm{or} \\ & M_{j}^- \geq M_{\mathrm{lim},i}^- ~\mathrm{and}~ M_{j}^+ \leq M_{\mathrm{lim},i}^+~.\\
\end{array}
\right.\\
\end{math}

\noindent
To continue, the denominator in Eq. \ref{eq:2dswml} represents the effective volume available to galaxy $i$. It is often written as:
\begin{equation}
    V_{\mathrm{eff},i} = \sum_{l} \frac{1}{\sum_{m} \sum_{n} H_{lmn} \Phi_{mn}},
\end{equation}
where the sums run over all mass bins $m$ and width bins $n$, and over all galaxy candidates $l$ that contribute to the effective volume of galaxy $i$. This is true only if its maximum detectable distance satisfies $D_{\mathrm{lim},l} > D_i$, with
\begin{equation}\label{eq:Dlim}
    D_{\rm lim} = D_i \times \left ( \frac{S_i}{S_{\rm lim}} \right )^{1/2}.
\end{equation}
The initial values of $\Phi_{mn}$ are usually set to a uniform distribution over the 2D grid, $\Phi_{mn} = 1/(mn\, \Delta M \Delta W)$ following Eq. \ref{sec:Hijk}. \\
\noindent
Using $V_{\mathrm{eff},i}$, the bivariate number density becomes:
\begin{equation}\label{eq:2dswml2}
    \Phi_{jk} = \frac{1}{\Delta M \Delta W} \sum_{i} \frac{1}{V_{\mathrm{eff},i}}.
\end{equation} 

\noindent
Before converting these estimes into physical number densities, $V_{\mathrm{eff},i}$ must be normalised. This is done by dividing by the normalisation factor $n_1$ from Eq. A.29 of \cite{Papastergis2013}. In practice, this step applies the minimum-variance estimator proposed by \cite{Davis1982b}, which assumes spherical symmetry and yields the survey's effective volume:
\begin{equation}\label{eq:vmax}
    V_{\rm survey} = \frac{1}{3} \Omega_{\rm survey} D^3_{max,i}\,,
\end{equation}
where $D_{max}$ is the maximum comoving distance reached by the survey (e.g. the corresponding to $z = 0.08$). $\Omega_{\rm survey}$ is the survey area expressed in steradians. \\

\noindent
Once $V_{\mathrm{eff},i}$ is normalised, one may derive either the velocity-width function (by summing over \hi{} mass; e.g. \citealt{Papastergis2011}) or the HIMF (by summing over linewidth; e.g. \citealt{Martin2010, Said2019}). Since our goal is to measure the HIMF, we obtain the mass function by marginalising Eq. \ref{eq:2dswml} over linewidth:
\begin{equation}
    \Phi_j = \sum_{k} \Phi_{jk} \Delta W.
\end{equation}
\noindent
Counting uncertainties in each bin $(j,k)$ are estimated using Poisson statistics:
\begin{equation}\label{eq:poisson2}
    \sigma^2_{jk}  = \frac{1}{\Delta M^2 \Delta W^2} \sum_{i} \frac{1}{V^2_{\mathrm{eff},i}}.
\end{equation}

\section{Measuring overdensity based on mass density contrast}\label{sec:app-ov-mass_density}

To derive a single representative \hi{} mass overdensity, $\delta_M$, we compute the ratio $\rho_{(\rm HI)}/\bar{\rho}_{(\alpha.100)}$ (following Eq. \ref{eq:overdensity_general}). 
We first determine the \hi{} mass density function, $\phi_j(M_{\rm HI})$, in each mass bin $j$, using an effective volume restricted to the velocity range of the region of interest (i.e. the VSCL walls velocity intervals). The \hi{} mass density contributed by each bin, $\rho_{(j,\rm HI)}$, is then obtained by multiplying the measured number density in that bin by the mean \hi{} mass of its galaxies:
\begin{equation}
    \rho_{(j, \rm HI)} = \phi_{j} \times \overline{M_j},
\end{equation}
where $\phi_j$ is the HIMF value (number density per cubic megaparsec per dex), and $\overline{M_j} = \frac{\sum_i M_i}{N_j}$ is the mean \hi{} mass of the $N_j$ galaxies in the bin. Using the measured mean mass rather than the bin centre yields a more accurate estimate of the characterstic mass contributing to the total \hi{} mass density. \\

\noindent
For comparison, we use the best-fitting HIMF from ALFALFA 100 to compute the reference number density in each mass bin, $\phi_{(\alpha.100)}$, representing the mean \hi{} density of the surrounding large-scale environment (see Section \ref{sec:results}). 
The reference densities are evaluated over the same \hi{} mass range sampled by the VSCL galaxies in each region, typically $10^{9.3}$ to $10^{10.6} ~h_{70}^{-2}\, \rm M_{\odot}$. 
We adopt the bin-centre mass, $M_j$, and calculate the corresponding reference \hi{} mass density as:
\begin{equation}
    \overline{\rho}_{(j, \alpha.100)} = \phi_{(j, \alpha.100)} \times M_j.
\end{equation}
We then compute the ratio $\rho_{(j,\rm HI)}/\bar{\rho}_{(j,\alpha.100)}$ in each mass bin and take the median over the mass range common to both samples. This median ratio provides the \hi{} mass overdensity estimate of the region. Mass bins containing no detected galaxies are excluded from the calculation. 

\section{Measuring overdensity based on number density contrast}\label{sec:app-ov-number_density}
To compute the radial number density $\rho(r)$ around each trial position $(\ell_0,b_0,cz_0)$, we first calculate the three-dimensional separation of every galaxy from the selected centre in units of $h^{-1} \, \rm Mpc$, which allows us to determine which galaxies lie within a cylinder of fixed velocity depth $\Delta(cz)$ defined as:
\begin{equation}
    cz_0 - \frac{\Delta(cz)}{2} \leq cz \leq cz_0 + \frac{\Delta(cz)}{2},
\end{equation}
and with increasing circular base of radius $r$. The procedure is as follows:
\begin{itemize}
    \item Convert angular offsets in longitude and latitude from degrees to radians
    \item Compute transverse separations at the fiducial distance $D_0$, derived from the Hubble-flow conversion $D=cz/H_0$, without further corrections, using the small-angle approximation:
    \begin{equation}\label{eq:transverse}
        s_{\perp} = D_0 \sqrt{(\Delta \ell \cos{b_0})^2 + (\Delta b)^2}
    \end{equation}
    \item The total galaxy number density within the velocity slice at the maximum radius is used to define the global mean density:
    \begin{equation}
        \bar{\rho} = \frac{N_{\rm tot}}{V_{\rm tot}}, 
    \end{equation}
    where $V_{\rm tot} = \pi \times r_{\rm max}^2 \times L_{\rm cyl}$, and $L_{\rm cyl} = (v_{bin}/100)\,h^{-1}\,$Mpc.
    \item We then compute the cumulative radial overdensity profile by counting galaxies within increasing projected radii, $N(<r)$, and compute the enclosed number density : 
    \begin{equation}\label{eq:rho_g}
        \rho(r) = \frac{N(<r)}{\pi \times r^2 \times L_{\rm cyl}}.
    \end{equation}
\end{itemize}
This analysis is then used to compute the full cumulative overdensity profile $1+\delta(r)$ at the trial position.

\subsection{Estimating regions of highest overdensities}\label{sec:ov_peak}
The region with the highest overdensities are located by selecting voxels satisfying a joint selection criterion: a median overdensity value $\widetilde{1+\delta_g} > 2.8$ and a score above 0.9 which define spatially contiguous structures. This score was assigned to each voxel to highlight overdensities that are both centrally concentrated but also spatially extended and then normalised by sorting all the scores in the voxels located at the same velocity slice from 0 to 1. For a voxel $i$, it is calculated as:
\begin{equation}
\mathrm{Score} =
\sqrt{\widetilde{(1+\delta_{g,i})}
\times
(1+\delta_{r=40\,h^{-1}\,\mathrm{Mpc},i})}
\end{equation}
Each connected region is then treated as an individual structure. The resulting peak overdensities are taken as the centre of mass of each structure, using the detection score as a weighting function.

\subsection{Uncertainty estimations}\label{sec:uncertainty}

We estimate the uncertainties on the overdensities, ($1+\delta$), using a non-parametric bootstrap procedure with $10000$ iterations. For the mass overdensity, ($1+\delta_M$), bootstrap samples of size $N$ (equal to the number of galaxies in the original dataset) are generated by randomly resampling the measured mass densities $\rho$ and $\bar{\rho}$ with replacement.\footnote{With replacement means that each value is returned to the pool after being drawn and can therefore be selected more than once, while others may not be selected at all.} For each iteration, we compute the median of the mass density ratio $(\rho/\bar{\rho})$, excluding non-finite and non-positive values. The distribution of these $10000$ bootstrap estimates is then used to derive the $2.5-97.5\%$ percentiles, yielding asymmetric 95\% confidence intervals that capture the non-Gaussian nature of the estimator. In cases where the effective sample size is too small or all bootstrap realisations fail, reliable uncertainty estimates cannot be obtained. Such measurements are marked with an asterisk $(^*)$, see, for example, Fig. \ref{fig:overdensity}. \\

\noindent
For the galaxy number overdensity ($1+\delta_g$), we apply the same approach by resampling the galaxy positions $(\ell,b,cz)$ with replacement. For each bootstrap realisation, the overdensity profile is recomputed using the cylindrical volume counting method. The resulting distributions of ($1+\delta_g$) at increasing radius are then used to determine the corresponding 95\% confidence intervals.

\section{Estimating the mass of a structure}\label{sec:supercluster mass}
The total mass of a structure may be approximated from:
\begin{equation}
    M = \Omega_m \rho_{\rm crit} (1+\delta) V,
\end{equation}
where $1+\delta$ is the overdensity within a spherical volume $V = \frac{4}{3} \pi R^3$ of radius $R$ (in units of $h^{-1} \, \rm Mpc$), $\Omega_m = 0.3$, and $\rho_{\rm crit}$ is the critical density, defined in Eq. 14 of \cite{Strauss1995} as:
\begin{equation}
\rho_{\rm crit}=\frac{3H_0^2}{8 \pi G} = 2.775 \times 10^{11}~h^2 \, \rm M_{\odot} \, Mpc^{-3}.
\end{equation}
\noindent
Substituting these expressions yields the commonly used relation for the mass enclosed within a radius $R$, as presented in Eq. 3 of \cite{Gramann2015}:
\begin{equation}\label{eq:supercluster_mass}
M(R) [h^{-1} \, \rm M_{\odot}]= 1.16 \times 10^{12} \Omega_m (1+\delta) R.
\end{equation}

\section{Additional overdensity plots}\label{sec:additional_plots}

\begin{figure*}
	\centering
    \includegraphics[width=\linewidth]{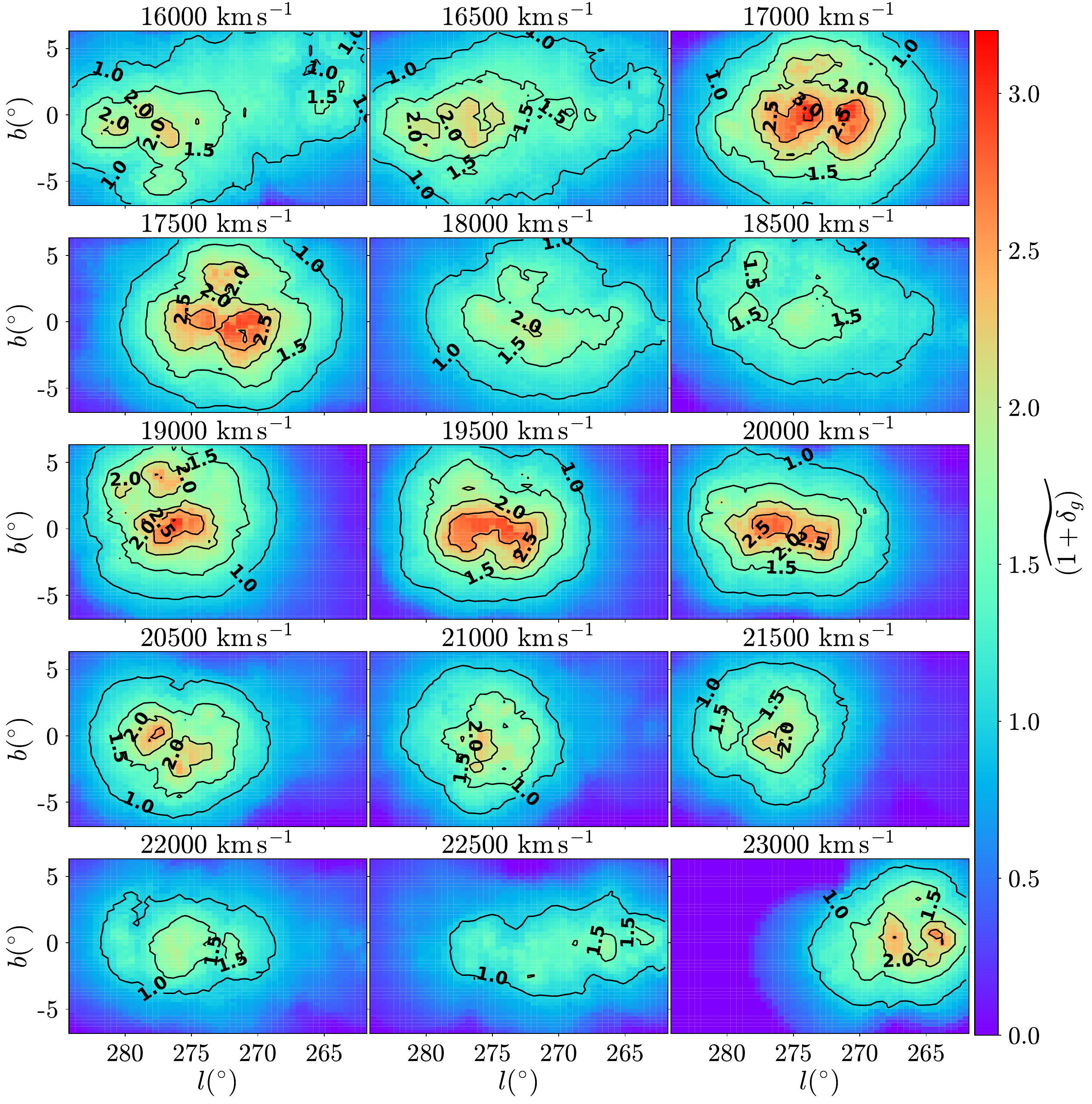}
	\caption{Evolution of the median galaxy overdensity field of the VSCL as a function of velocity (similar to the left panel of Fig. \ref{fig:3D overdensity slice}). Each panel shows a $(\ell,b)$ map constructed in 500 \kms{} velocity bins from $16000$ to $23000$ \kms{}.}
	\label{fig:comparison_profiles}
\end{figure*}

\begin{figure*}
	\centering
    \includegraphics[width=0.9\linewidth,height=0.9\textheight, keepaspectratio]{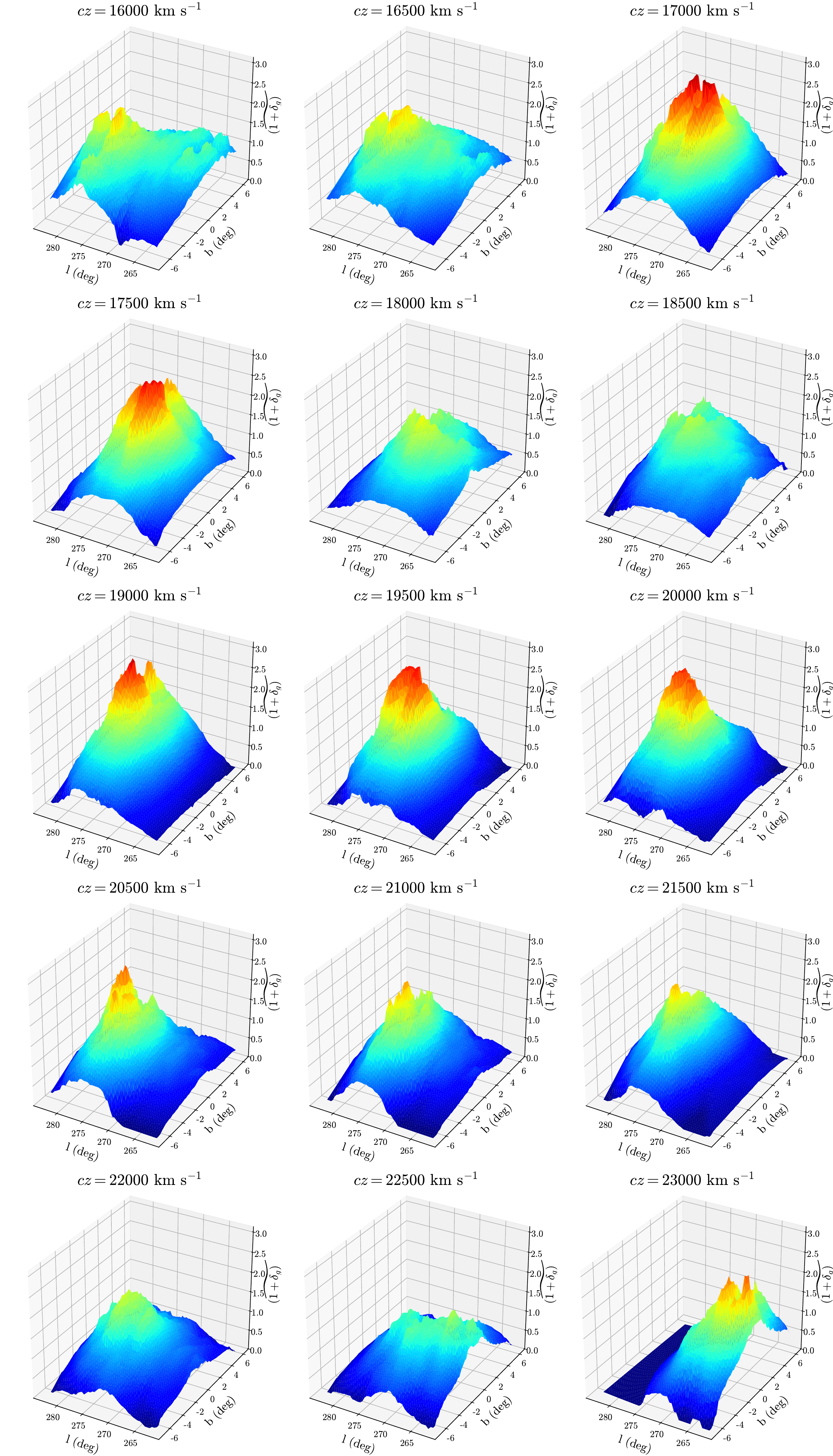}
	\caption{Figure similar to Fig. \ref{fig:comparison_profiles} but showing the three-dimensional representation of the VSCL median galaxy overdensity field as a function of velocity.}
	\label{fig:comparison_profiles_3D}
\end{figure*}

\end{appendix}
\end{document}